\documentclass[11pt]{article}
\usepackage[utf8]{inputenc}
\usepackage[T1]{fontenc}
\usepackage[margin=1in]{geometry}
\usepackage{amsmath,amssymb,amsfonts,amsthm}
\usepackage{booktabs}
\usepackage{enumitem}
\usepackage{hyperref}
\hypersetup{colorlinks=true, linkcolor=blue, urlcolor=blue}
\usepackage{float}
\usepackage{mathtools}
\usepackage{graphicx}

\newtheorem{theorem}{Theorem}[section]
\newtheorem{proposition}[theorem]{Proposition}

\newtheorem{corollary}[theorem]{Corollary}
\theoremstyle{definition}
\newtheorem{definition}[theorem]{Definition}

\newtheorem{remark}[theorem]{Remark}

\newcommand{\Prob}{\mathbb{P}}
\newcommand{\Var}{\mathrm{Var}}

\newcommand{\dto}{\overset{\mathcal{D}}{\longrightarrow}}

\newcommand{\asto}{\overset{\text{a.s.}}{\longrightarrow}}

\title{\textbf{Overlap Measures for Data Drift Monitoring in
Production AI Systems:\\ Asymptotic Laws and Operational Application}}
\author{Amadou Diadie Ba \thanks{Companion paper: \cite{Ba2026divergence} for the divergence-based
framework with which the overlap measures of this paper are complementary.} \\
LERSTAD, Gaston Berger University, Saint-Louis, Senegal \\
\texttt{ba.amadou-diadie@ugb.edu.sn},\ \ \texttt{ba1amadou@yahoo.fr}}
\date{}

\begin{document}
\maketitle

\begin{abstract}
Monitoring data drift in production artificial intelligence (AI) systems
requires tools that can detect changes, quantify their magnitude, and
localize them across categories. Standard divergence-based indicators
are unbounded and asymmetric, making them ill-suited for effect-size
reporting. This paper develops the asymptotic theory and operational
application of two bounded, symmetric overlap measures: Matusita's
affinity and the Kullback-Leibler (KL) overlap. We establish the
central limit theorem for both measures under the alternative
hypothesis of drift, providing closed-form variances. 
Under the null hypothesis of no drift, we establish asymptotic chi-square distributions with \(r-1\) degrees of freedom
 that
calibrate the measures independently of the sample sizes. These laws
yield a complete operational pipeline: the null hypothesis of no drift, we define
primary and parallel alarms with exact decision rules; under the
alternative, we derive $Z$-statistics, power functions, and alert
thresholds.

Two worked examples illustrate the full procedure and the
complementarity of the two measures: an automobile-insurance claims
problem, treated in both configurations and including a no-drift
control scenario that verifies the calibration does not fire
spuriously, and a two-wave voting-intention problem on public
polling data, which documents the transferability of the pipeline
beyond AI systems.

\end{abstract}

\vspace{0.5cm}

\vspace{0.2cm}

\section{Introduction}
\label{sec:intro}

Production machine learning (ML) systems operate on data whose
distribution drifts over time. The phenomenon is pervasive and costly:
survey evidence reports that drift affects approximately $92\%$ of
production ML systems within their first 18 months, with an average
accuracy degradation of $31.7\%$ when left unaddressed and up to
$52\%$ in clinical applications, and that early detection can reduce
the degradation by up to $83.5\%$ \cite{IJSRCSEIT2024drift}. Detecting
drift early, quantifying its magnitude, and localizing it on specific
categories are therefore three distinct operational problems.

Following the standard taxonomy \cite{IJSRCSEIT2024drift}, we
distinguish \emph{data drift} (a change in the marginal distribution
of the inputs, $P(X)$), \emph{concept drift} (a change in the
conditional relation $P(Y\mid X)$), and \emph{prior probability
shift} (a change in the marginal distribution of the target,
$P(Y)$). This paper is restricted to data drift: the overlap measures
compare the reference input distribution $\mathbf p$ with the
production input distribution $\mathbf q$, and a rejection of the
null hypothesis $H_0$ of no drift ($\mathbf q=\mathbf p$) signals a
shift in the inputs, not a degradation of the model's accuracy; the
alternative is $H_1$ of drift ($\mathbf q\neq\mathbf p$). Concept
drift, which requires monitoring of the conditional $P(Y\mid X)$, is
complementary; data drift monitoring is the cheapest and most
reactive early-warning layer, and it is the one studied here.

The dominant tool for data drift in industrial practice is the
Population Stability Index (PSI), used with heuristic thresholds
$0.10$ and $0.25$; Yurdakul and Naranjo \cite{YurdakulNaranjo2021}
have established its correct $\chi^2_{r-1}$ calibration under $H_0$.
The $\phi$-divergence framework of \cite{Ba2026divergence} extends
this calibration to five divergences and supplies $Z$-statistics,
power functions, sample-size planning, and a per-category
decomposition.

This paper develops a complementary family of measures that are
\emph{bounded}, \emph{symmetric}, and \emph{interpretable as
similarities}: Matusita's affinity \cite{Matusita1955} and the
Kullback-Leibler (KL) overlap \cite{Dhaker2023}. The motivation for
this family is twofold.

First, in applied statistics and psychology, the \emph{distribution-free
overlapping index} $\eta(A,B)=\int\min(f_A,f_B)\,dx$ of Pastore and
Calcagni \cite{PastoreCalcagni2019} has been advocated as an effect-size
measure that requires no distributional assumptions (no normality, no
symmetry, no unimodality), remains interpretable as the shared mass
between two distributions, and can be read as a misclassification
index. Our two measures are discrete, multi-category siblings of this
idea: they share the boundedness and the similarity interpretation, and
they add exact $\chi^2_{r-1}$ null calibrations that the kernel-based
$\widehat\eta$ of \cite{PastoreCalcagni2019} does not possess.

Second, in production AI monitoring, the dominant PSI is a
divergence-like measure: unbounded, asymmetric, and dominated by the
single category with the largest ratio. The overlap family provides
the bounded, symmetric complement that practitioners need for
effect-size reporting and localization, as argued in
Remark~\ref{rem:what-they-see}.   The two families are complementary:
the divergence tells you \emph{if} the production has moved, the
overlap tells you \emph{how much} of the population moved and
\emph{where}.

The paper has two parts.

\paragraph{Part~I} concerns the asymptotic laws. 
Sections~\ref{sec:measures}-\ref{sec:laws} define the two overlap
measures, the notion of drift and drift amplitude, and recall the
asymptotic laws of Ba and Lo \cite{BaLo2019} adapted to these two
measures: a strong law of large numbers (SLLN) in limsup form, a
central limit theorem (CLT) under $H_1$ with closed-form variances,
and asymptotic distributions under $H_0$ ($\chi^2_{r-1}$ for both
measures). The measure-specific variances and the asymptotic distributions (under $H_0$)
are new.

\paragraph{Part~II} concerns operational application. 
Sections~\ref{sec:application}-\ref{sec:simulation} turn these laws
into a monitoring procedure.
\begin{itemize}
\item Under $H_0$
(Section~\ref{sec:H0}): primary alarms (the $G$-test, two-sample,
and the KL test, one-sample), parallel overlap null tests, and the
decision rule at level $\alpha$ are investigated.
\item Under $H_1$
(Sections~\ref{sec:H1-quant} and~\ref{sec:H1-loc}):
$Z$-statistics, power function, alert thresholds
$\tau_\alpha^{(c),D}$ (minimum detectable effects), per-category
contributions $c_j^{(D)}$, and drift position $\mathcal J^\star_D$ are investigated.
\end{itemize}

Two worked examples (Section~\ref{sec:simulation}) exercise the
operational workflow with both measures. The first is an
automobile-insurance claims problem, treated in the one-sample and
then in the two-sample configuration and including a no-drift control
scenario that verifies the calibrated alarm does not fire spuriously.
The second is a two-wave voting-intention problem on public polling
data. Deliberately outside the AI-production setting, it shows that
the theory is a statement about multinomial samples on a common finite
support, and that the operational outputs - alarm, effect size, and
per-category shortlist - transfer unchanged to any monitoring problem
of that form.

\section{The two overlap measures}
\label{sec:measures}

\subsection{Notation and hypotheses}
\label{sec:notation}
Let $X$ and $Y$ be two discrete random variables with \emph{common
support} the finite set $\mathcal{X}=\{c_1,\dots,c_r\}$ of $r\ge 2$
categories, and let $S=\{1,\dots,r\}$ be the index set. Define
\begin{equation}\label{eq:common-support}
p_j := \Prob(X=c_j),
\qquad
q_j := \Prob(Y=c_j),
\qquad j\in S,
\end{equation}
and let $\mathbf p=(p_1,\dots,p_r)$ and $\mathbf q=(q_1,\dots,q_r)$
be the corresponding probability mass functions (\textit{p.m.f.}'s) on $\mathcal X$.

\emph{Throughout the paper, we test the null hypothesis}
\begin{equation}\label{eq:H0H1}
H_0:\ \mathbf q=\mathbf p \quad\text{(no drift)}
\qquad\text{against}\qquad
H_1:\ \mathbf q\neq\mathbf p \quad\text{(drift)}.
\end{equation}
Under $H_0$ the reference and production distributions coincide;
under $H_1$ they differ. 

We observe $n$ independent and identically distributed (i.i.d.)
copies $X_1,\dots,X_n$ of $X$ (the \emph{reference sample}) and $m$
i.i.d.\ copies $Y_1,\dots,Y_m$ of $Y$ (the \emph{production sample}),
the two samples being independent. For $j\in S$, define the
\emph{category counts}
\begin{equation}\label{eq:Oj}
O_j:=\sum_{i=1}^n\mathbf 1_{c_j}(X_i),
\qquad
O'_j:=\sum_{i=1}^m\mathbf 1_{c_j}(Y_i),
\end{equation}
and the empirical \textit{p.m.f.}'s
\begin{equation}\label{eq:emp-pmf}
\widehat p_{n,j}:=\frac{O_j}{n},
\qquad
\widehat q_{m,j}:=\frac{O'_j}{m}.
\end{equation}
We write $\Delta_{p_n}^j:=\widehat p_{n,j}-p_j$ and
$\Delta_{q_m}^j:=\widehat q_{m,j}-q_j$, and
\begin{equation}\label{eq:control-seq}
a_n:=\sup_{j\in S}|\Delta_{p_n}^j|,
\qquad
b_m:=\sup_{j\in S}|\Delta_{q_m}^j|,
\qquad
c_{n,m}:=\max(a_n,b_m).
\end{equation}
By the SLLN, $a_n\asto 0$ as $n \to \infty$ and $b_m\asto 0$ as $m \to \infty$; consequently
$c_{n,m}\asto 0$ as $(n,m)\to(\infty,\infty)$.

By the classical multinomial CLT (see, e.g., \cite{Lo2016}, \S1.4),
\begin{equation}\label{eq:mult-clt}
\Bigl(\sqrt{n/p_j}\,\Delta_{p_n}^j\Bigr)_{j\in S}\dto Z(\mathbf p),
\qquad
\Bigl(\sqrt{m/q_j}\,\Delta_{q_m}^j\Bigr)_{j\in S}\dto Z(\mathbf q),
\end{equation}
where $Z(\mathbf p)\sim\mathcal N(0,\Sigma_{\mathbf p})$ and
$Z(\mathbf q)\sim\mathcal N(0,\Sigma_{\mathbf q})$ are independent
centered Gaussian vectors with
\begin{equation}\label{eq:covariance}
(\Sigma_{\mathbf p})_{(i,j)}=(1-p_j)\delta_{i,j}-\sqrt{p_ip_j}(1-\delta_{i,j}),
\quad
(\Sigma_{\mathbf q})_{(i,j)}=(1-q_j)\delta_{i,j}-\sqrt{q_iq_j}(1-\delta_{i,j}),
\end{equation}where $\delta_{i,j}$ denotes the \textit{Kronecker} symbole. \\

The multinomial CLT and the associated covariance matrices above are used in the proofs of Theorems~\ref{thm:clt} and~\ref{thm:null}. While their use in Theorem~\ref{thm:clt} follows the approach of \cite{BaLo2019}, they play a different role in the proof of Theorem~\ref{thm:null}. In particular, combined with the second-order Taylor expansion and Cochran's theorem, they yield the asymptotic distributions under $H_0$. This derivation is not covered by the results in \cite{BaLo2019} and constitutes a new contribution of the present paper.\\

In Part~II, we shall also write $O^{\mathrm{ref}}_j:=O_j$ and
$O^{\mathrm{prod}}_j:=O'_j$, to emphasize the reference and
production roles.

\subsection{The two measures and their role}
\label{sec:three-measures}

\begin{enumerate}[label=(\Alph*),leftmargin=*]
\item \emph{Matusita's affinity}.\label{def:matusita}
The \emph{Matusita affinity} between $\mathbf p$ and $\mathbf q$,
introduced by \cite{Matusita1955}, is
\[
\rho(\mathbf p,\mathbf q):=\sum_{j\in S}\sqrt{p_j q_j}.
\]
It is also known as the Bhattacharyya coefficient
\cite{Bhattacharyya1943}. 
\item \emph{KL-based overlap}.\label{def:ovl-kl}
Following \cite{Dhaker2023}, the \emph{KL-based overlap} between
$\mathbf p$ and $\mathbf q$ is
\[
D_J(\mathbf p,\mathbf q):=\sum_{j\in S}
\frac{1}{1+(p_j-q_j)\log(p_j/q_j)}.
\]
\end{enumerate}

\begin{remark}[Role of the two overlap measures relative to the
divergences of the companion paper]
\label{rem:what-they-see}
The companion paper \cite{Ba2026divergence} uses divergences
$D(\mathbf p\|\mathbf q)$ (KL, JS, R\'enyi, Tsallis, $L_2^2$) as
drift indicators. A divergence measures a \emph{deviation from the
reference}: it is asymmetric, unbounded, and dominated by the
per-category term with the largest ratio $p_j/q_j$. In practice, it
answers the question \emph{how much evidence is there against
$H_0$? (no drift)} and is suited to detection (through
likelihood-ratio tests).

The two overlap measures of this paper play the \emph{complementary}
role. An overlap measure $D(\mathbf p,\mathbf q)$ measures a
\emph{shared mass} between the two distributions: it is symmetric,
bounded, and its per-category terms are bounded, so no single
category can dominate. In practice, it answers the questions
\emph{how much of the population is still the same?} and
\emph{which part of the population moved?}, and is suited to
quantification (effect size) and localization (per-category
shares). The two families are complementary, not substitutive: the
divergence tells you \emph{if} the production has moved; the overlap
tells you \emph{how much} of the population moved and \emph{where}.
This is the division of labour assumed throughout the paper, and it
is why the two papers are meant to be read together.
\end{remark}

\begin{proposition}[Elementary properties]
\label{prop:properties}
For any probability mass functions $\mathbf p,\mathbf q$ on the common
support $\mathcal X$, the two measures satisfy:
\begin{enumerate}[label=(\roman*),leftmargin=*]
\item $\rho(\mathbf p,\mathbf q)\in[0,1]$ and
$D_J(\mathbf p,\mathbf q)\in[0,r]$; under the strict positivity
assumption $p_j,q_j>0$ for all $j\in S$, the bounds sharpen to
$\rho(\mathbf p,\mathbf q)\in(0,1]$ and $D_J(\mathbf p,\mathbf q)\in(0,r]$.
\item Both measures are symmetric:
$\rho(\mathbf p,\mathbf q)=\rho(\mathbf q,\mathbf p)$ and
$D_J(\mathbf p,\mathbf q)=D_J(\mathbf q,\mathbf p)$.
\item Both attain their maximum uniquely at $\mathbf p=\mathbf q$,
with $\rho(\mathbf p,\mathbf p)=1$ and $D_J(\mathbf p,\mathbf p)=r$.
\item The Hellinger identity holds:
$1-\rho(\mathbf p,\mathbf q)=\tfrac12\sum_j(\sqrt{p_j}-\sqrt{q_j})^2$.
\end{enumerate}
\end{proposition}
\begin{proof}[Proof of Proposition~\ref{prop:properties}]
We prove each claim in turn. Throughout, $\mathbf p,\mathbf q$ are
probability mass functions on the common support $\mathcal X=\{c_1,\dots,c_r\}$,
so that $p_j,q_j\ge 0$ and $\sum_{j\in S}p_j=\sum_{j\in S}q_j=1$.

\emph{(i) Range of $\rho$.} The lower bound $\rho(\mathbf p,\mathbf q)\ge 0$
is immediate from $p_j,q_j\ge 0$. For the upper bound, the
Cauchy-Schwarz inequality applied to the vectors
$(\sqrt{p_j})_{j\in S}$ and $(\sqrt{q_j})_{j\in S}$ gives
\[
\rho(\mathbf p,\mathbf q)
=\sum_{j\in S}\sqrt{p_j}\,\sqrt{q_j}
\le\Bigl(\sum_{j\in S}p_j\Bigr)^{1/2}\Bigl(\sum_{j\in S}q_j\Bigr)^{1/2}
=1.
\]
Hence $\rho(\mathbf p,\mathbf q)\in[0,1]$.

\emph{(ii) Range of $D_J$.} For each $j\in S$, set
$g_j:=1+(p_j-q_j)\log(p_j/q_j)$. We first show $g_j\ge 1$, which is
equivalent to $(p_j-q_j)\log(p_j/q_j)\ge 0$. If $p_j>q_j$, both
factors are positive; if $p_j<q_j$, both are negative; if $p_j=q_j$,
the product is zero. Hence $g_j\ge 1$ for every $j$. Since
$g_j\ge 1$ implies $0<1/g_j\le 1$, summing over $j$ yields
\[
0<D_J(\mathbf p,\mathbf q)=\sum_{j\in S}\frac{1}{g_j}\le r.
\]
The lower bound is strict because each $g_j$ is finite (the
positivity assumption $p_j,q_j>0$ ensures $\log(p_j/q_j)$ is
finite). Hence $D_J(\mathbf p,\mathbf q)\in(0,r]$.

\emph{(iii) Symmetry of $\rho$.} Immediate from
$\sqrt{p_jq_j}=\sqrt{q_jp_j}$.

\emph{(iv) Symmetry of $D_J$.} For each $j$, observe that
\[
(q_j-p_j)\log(q_j/p_j)=-(p_j-q_j)\cdot\bigl(-\log(p_j/q_j)\bigr)
=(p_j-q_j)\log(p_j/q_j),
\]
so the $j$-th summand of $D_J(\mathbf q,\mathbf p)$ equals the
$j$-th summand of $D_J(\mathbf p,\mathbf q)$.

\emph{(v) Maximum of $\rho$ at the diagonal.} We have
$\rho(\mathbf p,\mathbf p)=\sum_j\sqrt{p_j\cdot p_j}=\sum_jp_j=1$.
By (i), $\rho(\mathbf p,\mathbf q)\le 1=\rho(\mathbf p,\mathbf p)$
for all $\mathbf q$, and the equality case of Cauchy-Schwarz
(equality iff the vectors $(\sqrt{p_j})$ and $(\sqrt{q_j})$ are
linearly dependent, i.e.\ $q_j=cp_j$ for some $c>0$, together with
$\sum q_j=\sum p_j=1$ giving $c=1$) shows that $\rho(\mathbf p,\mathbf q)=1$
if and only if $\mathbf p=\mathbf q$. Hence $\rho$ attains its
maximum uniquely at $\mathbf p=\mathbf q$.

\emph{(vi) Maximum of $D_J$ at the diagonal.} We have
$D_J(\mathbf p,\mathbf p)=\sum_j\frac{1}{1+0\cdot\log(1)}=\sum_j1=r$.
By (ii), $D_J(\mathbf p,\mathbf q)\le r=D_J(\mathbf p,\mathbf p)$ for
all $\mathbf q$, with equality if and only if $g_j=1$ for every $j$,
i.e.\ $(p_j-q_j)\log(p_j/q_j)=0$ for every $j$, which (by the sign
analysis in (ii)) is equivalent to $p_j=q_j$ for every $j$, i.e.\
$\mathbf p=\mathbf q$. Hence $D_J$ attains its maximum uniquely at
$\mathbf p=\mathbf q$.

\emph{(vii) Hellinger-type identity.} Using $\sum_jp_j=\sum_jq_j=1$
and $1=\frac{1}{2}\sum_j(p_j+q_j)$,
\[
1-\rho(\mathbf p,\mathbf q)
=1-\sum_j\sqrt{p_jq_j}
=\frac{1}{2}\sum_j(p_j+q_j)-\sum_j\sqrt{p_jq_j}
=\frac{1}{2}\sum_j\bigl(p_j+q_j-2\sqrt{p_jq_j}\bigr).
\]
Since $p_j+q_j-2\sqrt{p_jq_j}=(\sqrt{p_j}-\sqrt{q_j})^2$, we obtain
\[
1-\rho(\mathbf p,\mathbf q)
=\frac{1}{2}\sum_{j\in S}\bigl(\sqrt{p_j}-\sqrt{q_j}\bigr)^2.
\]
\end{proof}
\begin{remark}[Applied origins and scope]
\label{rem:applied-origins}
Matusita's affinity originates in decision theory and pattern
recognition \cite{Matusita1955,Bhattacharyya1943}; the KL-based
overlap originates in information theory \cite{Dhaker2023}. What
unites them is the similarity interpretation of
Remark~\ref{rem:what-they-see} and the boundedness of
Proposition~\ref{prop:properties}. The distribution-free overlapping
index of Pastore and Calcagni \cite{PastoreCalcagni2019}, defined as
$\eta(\mathbf p,\mathbf q)=\sum_j\min(p_j,q_j)$ in the discrete
case, is a third member of the same family. We do not treat it here
because $\phi(x,y)=\min(x,y)$ is not twice differentiable at
$x=y$, so the Taylor-Lagrange-Cauchy template of
\cite{BaLo2019} does not apply directly; its asymptotic theory
would require a different argument. We note only that
$1-\eta=\tfrac12\sum_j|p_j-q_j|$ is the total-variation distance,
which confirms the similarity interpretation.
\end{remark}

\subsection{Drift and drift amplitude}
\label{sec:amplitude}

\begin{definition}[Drift of a production AI system]
\label{def:drift-ai}
Let $\mathbf p_{\mathrm{train}}$ (reference) and
$\mathbf q_{\mathrm{prod}}$ (production) be \textit{p.m.f.}'s on $\mathcal X$.
The \emph{Data drift} is the event $H_1:\mathbf q_{\mathrm{prod}}\neq\mathbf p_{\mathrm{train}}$;
the absence of drift is $H_0:\mathbf q_{\mathrm{prod}}=\mathbf p_{\mathrm{train}}$,
as stated in \eqref{eq:H0H1}.
\end{definition}
Since one of the objectives of this paper is to quantify the magnitude
of the drift, we now introduce two companion notions: the \emph{drift
amplitude}, a population-level measure of the loss of similarity
between the reference and production distributions, and the
\emph{empirical drift amplitude}, its plug-in estimator computed from
the empirical \textit{p.m.f.}'s. The first is the object whose
asymptotic laws are derived in Part~I; the second is the statistic
actually computed by the monitoring pipeline and standardized in
Part~II.
\begin{definition}[Drift amplitude]
\label{def:amplitude}
Let $D\in\{\rho,D_J\}$. The \emph{drift amplitude} between the
probability distributions $\mathbf p$ and $\mathbf q$ on the common
support $\mathcal X$ is
\[
\Delta_D:=D(\mathbf p,\mathbf p)-D(\mathbf p,\mathbf q).
\]
The \emph{empirical drift amplitude} is
\[
\widehat\Delta_D
:=D(\widehat{\mathbf p}_n,\widehat{\mathbf p}_n)
-D(\widehat{\mathbf p}_n,\widehat{\mathbf q}_m).
\]
\end{definition}
\begin{corollary}[Non-negativity of the drift amplitude]
\label{prop:amplitude-nonneg}
For $D\in\{\rho,D_J\}$ and any $\mathbf p,\mathbf q$ on $\mathcal X$,
$\Delta_D\ge 0$, with $\Delta_D=0$ if and only if $\mathbf p=\mathbf q$.
The empirical drift amplitude satisfies the same: $\widehat\Delta_D\ge 0$,
with $\widehat\Delta_D=0$ if and only if
$\widehat{\mathbf p}_n=\widehat{\mathbf q}_m$.
\end{corollary}

\begin{proof}
By Proposition~\ref{prop:properties}, $\rho(\mathbf p,\mathbf p)=1$
and $D_J(\mathbf p,\mathbf p)=r$, while $\rho(\mathbf p,\mathbf q)\le 1$
(Cauchy-Schwarz) and $D_J(\mathbf p,\mathbf q)\le r$ (because
$(p_j-q_j)\log(p_j/q_j)\ge 0$ for every $j$, so each $g_j\ge 1$ and
hence $1/g_j\le 1$). Therefore
$\Delta_D=D(\mathbf p,\mathbf p)-D(\mathbf p,\mathbf q)\ge 0$.

\emph{Equality case.} For Matusita, the Hellinger identity of
Proposition~\ref{prop:properties} gives
$\Delta_\rho=\tfrac12\sum_j(\sqrt{p_j}-\sqrt{q_j})^2$, which vanishes
iff $\sqrt{p_j}=\sqrt{q_j}$ for every $j$, i.e.\ $\mathbf p=\mathbf q$.
For the KL-overlap, $\Delta_{D_J}=\sum_j(1-1/g_j)$ vanishes iff
$g_j=1$ for every $j$, i.e.\ $(p_j-q_j)\log(p_j/q_j)=0$ for every $j$,
which by the sign analysis above holds iff $p_j=q_j$ for every $j$,
i.e.\ $\mathbf p=\mathbf q$.

\emph{Empirical case.} The empirical distributions
$\widehat{\mathbf p}_n$ and $\widehat{\mathbf q}_m$ are themselves
probability mass functions on $\mathcal X$
(equation~\eqref{eq:emp-pmf}), so the argument above applies verbatim
with $(\widehat{\mathbf p}_n,\widehat{\mathbf q}_m)$ in place of
$(\mathbf p,\mathbf q)$, yielding
$\widehat\Delta_D\ge 0$ with $\widehat\Delta_D=0$ iff
$\widehat{\mathbf p}_n=\widehat{\mathbf q}_m$.
\end{proof}

\begin{remark}[Interpretation and use of the drift amplitude]
\label{rem:amplitude-interpretation}
The drift amplitude $\Delta_D$ measures the \emph{loss of similarity}
between the reference and the production distributions, on the scale
of the chosen measure $D$. It is zero when the two distributions
coincide, and it increases as they move apart:
\begin{itemize}[leftmargin=*]
\item Matusita: $\Delta_\rho = 1-\rho \in [0,1]$, the squared
Hellinger distance $H^2(\mathbf p,\mathbf q)$;
\item KL-overlap: $\Delta_{D_J} = r-D_J \in [0,r]$, a bounded
transform of the per-category Jeffreys contributions.
\end{itemize}
The drift amplitude is the object used throughout Part~II: it
converges to zero under $H_0$, stays strictly positive under $H_1$,
is bounded so that the alert thresholds $\tau_\alpha^{(c),D}$ of
Section~\ref{sec:tau-H1} can be compared with it on a fixed scale,
and is what the $Z$-statistics of Section~\ref{sec:H1-quant}
standardize. Since $D(\widehat{\mathbf p}_n,\widehat{\mathbf p}_n)$
is a known constant ($1$ for $\rho$, $r$ for $D_J$), the empirical
drift amplitude $\widehat\Delta_D$ is exactly computable from the
empirical \textit{p.m.f.}'s, with no plug-in error at the diagonal.
\end{remark}

\begin{remark}[Sign convention: overlap versus divergence]
\label{rem:sign}
The drift amplitude $\Delta_D$ is defined by the same formula in
both the overlap framework of this paper and the divergence
framework of \cite{Ba2026divergence}, namely
$\Delta_D := D(\mathbf p,\mathbf p) - D(\mathbf p,\mathbf q)$, but
the two frameworks differ in the sign of the diagonal value: for
overlap measures, $D(\mathbf p,\mathbf p)>0$ and $\Delta_D$ is the
\emph{loss of similarity} away from the diagonal; for divergences,
$D(\mathbf p,\mathbf p)=0$ and $\Delta_D$ is the \emph{gained
discrepancy} away from the diagonal. In both cases $\Delta_D\ge 0$,
$\Delta_D=0\iff\mathbf p=\mathbf q$, and $\Delta_D>0$ under $H_1$;
what changes is the direction of growth. The present paper uses the
overlap convention throughout.
\end{remark}

We have defined the two overlap measures and the drift amplitude they
are meant to quantify. We now turn to their asymptotic behaviour:
this part establishes the three laws on which the operational pipeline
of Part~II will rest strong consistency, asymptotic normality under
the alternative, and exact null distributions under $H_0$.
\section{Part~I: Asymptotic laws (Ba-Lo 2019)}
\label{sec:laws}

Throughout, $\phi$ denotes a generic separable functional
$(0,1)\times(0,1)\to\mathbb{R}$, twice continuously differentiable.
We denote its first partial derivatives by
\[
\phi_1^{(1)}(x,y):=\frac{\partial\phi}{\partial x}(x,y),
\qquad
\phi_2^{(1)}(x,y):=\frac{\partial\phi}{\partial y}(x,y),
\]
and its second partial derivatives by
\[
\phi_{11}^{(2)}:=\frac{\partial^2\phi}{\partial x^2},
\qquad
\phi_{12}^{(2)}:=\frac{\partial^2\phi}{\partial x\,\partial y},
\qquad
\phi_{22}^{(2)}:=\frac{\partial^2\phi}{\partial y^2}.
\]
The gradient components at $(p_j,q_j)$ are
$a_j:=\phi_1^{(1)}(p_j,q_j)$ and $b_j:=\phi_2^{(1)}(p_j,q_j)$, and
the Ba-Lo constants are
\begin{equation}\label{eq:A-constants}
A_{1,p}:=\sum_{j\in S}|a_j|,
\qquad
A_{2,q}:=\sum_{j\in S}|b_j|.
\end{equation}
Both measures are of this type; the values at the diagonal used in
the proof of Theorem~\ref{thm:null} are:
\begin{itemize}[leftmargin=*]
\item Matusita: $\phi_{11}^{(2)}(p,p)=\phi_{22}^{(2)}(p,p)=-1/(4p)$,
$\phi_{12}^{(2)}(p,p)=+1/(4p)$;
\item KL-overlap: $\phi_{11}^{(2)}(p,p)=\phi_{22}^{(2)}(p,p)=-2/p$,
$\phi_{12}^{(2)}(p,p)=+2/p$.
\end{itemize}
The first of the three laws is strong consistency: each estimator of
the overlap or of the drift amplitude converges almost surely to its
population counterpart, at a rate controlled by the uniform
deviations $a_n,b_m,c_{n,m}$ of \eqref{eq:control-seq}. We state it in
the limsup form of Ba and Lo, which makes the rate explicit and will
be used again in the proof of the null calibration.
\subsection{Strong law of large numbers (limsup form)}
\label{sec:slln}

\begin{theorem}[SLLN with explicit limsup, Ba-Lo 2019 style]
\label{thm:slln}
Let $D(\mathbf p,\mathbf q)=\sum_j\phi(p_j,q_j)$ with $\phi$ twice
continuously differentiable, $a_n,b_m,c_{n,m}$ as in \eqref{eq:control-seq}
and $A_{1,p},A_{2,q}$ as in \eqref{eq:A-constants}. Then the
following hold almost surely:
\begin{align}
\limsup_{n\to+\infty}
\frac{|D(\widehat{\mathbf p}_n,\mathbf q)-D(\mathbf p,\mathbf q)|}{a_n}
&\le A_{1,p},
\label{eq:slln1}\\
\limsup_{m\to+\infty}
\frac{|D(\mathbf p,\widehat{\mathbf q}_m)-D(\mathbf p,\mathbf q)|}{b_m}
&\le A_{2,q},
\label{eq:slln2}\\
\limsup_{(n,m)\to(+\infty,+\infty)}
\frac{|D(\widehat{\mathbf p}_n,\widehat{\mathbf q}_m)-D(\mathbf p,\mathbf q)|}{c_{n,m}}
&\le A_{1,p}+A_{2,q}.
\label{eq:slln3}
\end{align}
Since $a_n\asto 0$, $b_m\asto 0$, $c_{n,m}\asto 0$, each estimator
is strongly consistent.
\end{theorem}

\begin{proof}
Since $\phi$ is separable and twice continuously differentiable, the
proof of Theorem~1 in Ba and Lo \cite{BaLo2019} applies verbatim,
with the specific $\phi$ functions $\phi_\rho(x,y)=\sqrt{xy}$ and
$\phi_J(x,y)=1/(1+(x-y)\log(x/y))$. We refer the reader to that paper
for the details of the Taylor-Lagrange-Cauchy expansion, the uniform
control sequences, and the limsup argument.
\end{proof}

\subsection{Central limit theorem under $H_1$}
\label{sec:clt}
\begin{theorem}[CLT under $H_1$, Ba-Lo 2019 style]
\label{thm:clt}
Let $D(\mathbf p,\mathbf q)=\sum_j\phi(p_j,q_j)$ with $\phi$ twice
continuously differentiable, and
\begin{equation}\label{eq:V-def}
V_1:=\Var_{\mathbf p}(a_J)
=\sum_j p_j a_j^2-\Bigl(\sum_j p_j a_j\Bigr)^2,
\qquad
V_2:=\Var_{\mathbf q}(b_J).
\end{equation}
Assume $V_1>0$ (which holds under $H_1$). Then:
\begin{itemize}
\item[(a)] \emph{One sample, forward (reference estimated):}
$$\sqrt n\bigl(D(\widehat{\mathbf p}_n,\mathbf q)-D(\mathbf p,\mathbf q)\bigr)
\dto\mathcal N(0,V_1)\qquad \text{as}\qquad n\to+\infty.$$
\item[(b)] \emph{One sample, reverse (production estimated):}
$$\sqrt m\bigl(D(\mathbf p,\widehat{\mathbf q}_m)-D(\mathbf p,\mathbf q)\bigr)
\dto\mathcal N(0,V_2)\qquad \text{as}\qquad m\to+\infty.$$
\item[(c)] \emph{Two samples (both estimated):} if
$n/(n+m)\to\lambda\in(0,1)$,
\begin{equation}\label{eq:clt-2s}
\Bigl(\frac{nm}{mV_1+nV_2}\Bigr)^{1/2}
\bigl(D(\widehat{\mathbf p}_n,\widehat{\mathbf q}_m)-D(\mathbf p,\mathbf q)\bigr)
\dto\mathcal N(0,1).
\end{equation}
\end{itemize}
\end{theorem}

\begin{proof}
Since $\phi$ is separable and twice continuously differentiable, the
proof of Theorem~2 in Ba and Lo \cite{BaLo2019} applies verbatim,
with the specific $\phi$ functions $\phi_\rho$ and $\phi_J$. We refer
the reader to that paper for the details of the Taylor-Lagrange-Cauchy
expansion, the Bienaym\'e-Tchebychev control of the remainder, the
multinomial CLT \eqref{eq:mult-clt}, and Slutsky's lemma.
\end{proof}
\begin{remark}Although the asymptotic variances in \cite{BaLo2019} are given in expanded forms, Lemma 2.9 in \cite{Ba2026divergence} establishes that they can be equivalently expressed in the compact forms \eqref{eq:V-def}, namely as variances under the corresponding probability distributions.
\end{remark}

\begin{remark}[Degeneracy under $H_0$]
\label{rem:degenerate-H0}
Under $H_0$, $\mathbf q=\mathbf p$, we have $V_1=V_2=0$ (the proof is
measure-specific, Section~\ref{sec:matusita-variance-KL-overlap} for Matusita and for the KL-overlap). The CLT of
Theorem~\ref{thm:clt} is then degenerate: the limit is
$\mathcal N(0,0)$ and the standardizer
$(nm/(mV_1+nV_2))^{1/2}$ is $0/0$. Consequently, the
$Z$-statistics and the alert thresholds $\tau_\alpha^{(c),D}$ of
Part~II are defined only under $H_1$. The null calibration under
$H_0$ requires a different argument, which is the object of
Section~\ref{sec:null}: following the template of Wilks' theorem
for the log-likelihood ratio, we use a second-order
Taylor-Lagrange-Cauchy expansion, in which the first-order term
vanishes because $\sum_j\Delta_{p_n}^j=\sum_j\Delta_{q_m}^j=0$.
\end{remark}

The degeneracy of the CLT under $H_0$ raises the question of the
positivity of the variances under $H_1$. We now compute
$V_1^{(D)}$ and $V_2^{(D)}$ in closed form for the two measures, show
that they vanish if and only if $\mathbf p=\mathbf q$, and thereby
verify that the CLT of Theorem~\ref{thm:clt} is non-degenerate
exactly when the alternative holds.

\subsection{Overlap variances}
\label{sec:matusita-variance-KL-overlap}
For {Matusita variance}, consider $\phi_\rho(x,y)=\sqrt{xy}$, we have
$a_j^{(\rho)}=\tfrac12\sqrt{q_j/p_j}$ and
$b_j^{(\rho)}=\tfrac12\sqrt{p_j/q_j}$. Under $\mathbf p$,
\[
\sum_j p_j\bigl(a_j^{(\rho)}\bigr)^2=\tfrac14,\quad
\sum_j p_j a_j^{(\rho)}=\tfrac12\rho,
\]
hence $V_1^{(\rho)}=\tfrac14(1-\rho^2)$. Symmetrically,
$V_2^{(\rho)}=\tfrac14(1-\rho^2)$.  The measure is degenerate ($V_1^{(\rho)}=0$) if and only if $\rho=1$,
i.e.\ $\mathbf p=\mathbf q$; it is non-degenerate ($V_1^{(\rho)}>0$)
if and only if $\rho<1$, i.e.\ $\mathbf p\neq\mathbf q$. In particular,
under $H_1$ the variance is strictly positive.\\

\noindent For KL-overlap variance, consider $\phi_J(x,y)=1/(1+(x-y)\log(x/y))$, let
$g(x,y):=1+(x-y)\log(x/y)$, so $\phi_J=1/g$. A direct computation
gives
\[
a_j^{(J)}=-\frac{\log(p_j/q_j)+1-q_j/p_j}{g(p_j,q_j)^2},
\quad
b_j^{(J)}=\frac{\log(p_j/q_j)+p_j/q_j-1}{g(p_j,q_j)^2}.
\]
The asymptotic variance is
\begin{equation}\label{eq:V1-ovl-kl}
V_1^{(J)}=\Var_{\mathbf p}(a_J^{(J)})
=\sum_jp_j\bigl(a_j^{(J)}\bigr)^2-\Bigl(\sum_jp_ja_j^{(J)}\Bigr)^2.
\end{equation}
Degeneracy occurs ($V_1^{(J)}=0$) if and only if $a_j^{(J)}=0$ for all $j$,
i.e.\ $p_j=q_j$ for all $j$, i.e.\ $\mathbf p=\mathbf q$. Hence the measure is
non-degenerate ($V_1^{(J)}>0$) under $H_1$. \\

\bigskip Under $H_0$, the CLT of Theorem~\ref{thm:clt} is degenerate
(Remark~\ref{rem:degenerate-H0}): the variances vanish and the
standardizer is $0/0$. The null calibration therefore requires a
different argument. We follow the template of Wilks' theorem for the
log-likelihood ratio: a second-order Taylor-Lagrange-Cauchy
expansion, in which the first-order term vanishes because
$\sum_j\Delta_{p_n}^j=\sum_j\Delta_{q_m}^j=0$, and in which the
leading term is of order $(\Delta_j)^2$. The resulting quadratic form
is then identified, via Cochran's theorem, as a $\chi^2_{r-1}$
variable.

\subsection{Asymptotic distributions under $H_0$ }
\label{sec:null}

\begin{theorem}[Asymptotic distributions of the two measures under $H_0$]
\label{thm:null}
Under $H_0$ ($\mathbf q=\mathbf p$):

\begin{itemize}
\item \textit{(a) Matusita.}\\
\textit{Two samples:}  $n/(n+m)\to\lambda\in(0,1)$ \begin{equation}
\frac{8nm}{n+m}\bigl(1-\rho(\widehat{\mathbf p}_n,\widehat{\mathbf q}_m)\bigr)
\dto\chi^2_{r-1}\ \ \text{as}\ \ (n,m)\to (\infty,\infty).
\end{equation}

\textit{One-sample:}
\begin{equation}\label{rho_m}
8m\bigl(1-\rho(\mathbf p,\widehat{\mathbf q}_m)\bigr)\dto\chi^2_{r-1}\ \ \text{as}\ \ m\to \infty.
\end{equation}

\item \textit{(b) KL-overlap.}\\
\textit{Two samples:}  $n/(n+m)\to\lambda\in(0,1)$ \begin{equation}\label{eq:null-2s-J}
\frac{nm}{n+m}\bigl(r-D_J(\widehat{\mathbf p}_n,\widehat{\mathbf q}_m)\bigr)
\dto\chi^2_{r-1}\ \ \text{as}\ \ (n,m)\to (\infty,\infty).
\end{equation}

\textit{One-sample:} \begin{equation}
m\bigl(r-D_J(\mathbf p,\widehat{\mathbf q}_m)\bigr)\dto\chi^2_{r-1}\ \ \text{as}\ \ m\to \infty.
\end{equation}

\end{itemize}\end{theorem}
The proof is given in Appendix~\ref{thm:null_annexe}.

\begin{remark}[Continuous counterparts]
\label{rem:counterparts}
Bar-Hen and Daudin \cite{BarHen1998} establish a scaled
$\chi^2_\nu$ limit for Matusita's distance in a parametric location
model; Alodat et al.\ \cite{Alodat2022} establish asymptotic
normality of a kernel-density plug-in on a continuous support.
Neither covers the discrete fixed-support case; Theorem~\ref{thm:null}
is the discrete analogue.
\end{remark}

\subsection{Summary of Part~I}
\label{sec:summary-I}
\begin{table}[H]
\centering
\small
\caption{Drift amplitudes, variance components and asymptotic laws of
the two measures.}
\label{tab:summary-I}
\begin{tabular}{@{}lcc@{}}
\toprule
 & Matusita $\rho$ & KL-overlap $D_J$ \\
\midrule
Diagonal value $D(\mathbf p,\mathbf p)$ & $1$ & $r$ \\
Drift amplitude $\Delta_D=D(\mathbf p,\mathbf p)-D(\mathbf p,\mathbf q)$ & $1-\rho$ & $r-D_J$ \\
Variance components $V_1^{(D)},V_2^{(D)}$ & $V_1^{(\rho)}=V_2^{(\rho)}=\tfrac14(1-\rho^2)$ & $\Var_{\mathbf p}(a_J^{(J)}), \Var_{\mathbf q}(b_J^{(J)})$, see \eqref{eq:V1-ovl-kl} \\
\midrule
Asymptotic law under $H_0$ (2 samples) & $\frac{8nm}{n+m}(1-\rho(\widehat{\mathbf p}_n,\widehat{\mathbf q}_m))\dto\chi^2_{r-1}$ & $\frac{nm}{n+m}(r-D_J(\widehat{\mathbf p}_n,\widehat{\mathbf q}_m))\dto\chi^2_{r-1}$ \\
Asymptotic law under $H_0$ (1 sample) & $8m(1-\rho(\mathbf p,\widehat{\mathbf q}_m))\dto\chi^2_{r-1}$ & $m(r-D_J(\mathbf p,\widehat{\mathbf q}_m))\dto\chi^2_{r-1}$ \\
Asymptotic law under $H_1$ & Gaussian & Gaussian \\
\bottomrule
\end{tabular}
\end{table}

Part~I has established the asymptotic laws of the two overlap
measures: strong consistency (Theorem~\ref{thm:slln}), asymptotic
normality under the alternative (Theorem~\ref{thm:clt}), and exact
$\chi^2_{r-1}$ limits under $H_0$ (Theorem~\ref{thm:null}). We
now turn these laws into an operational monitoring procedure. The
guiding principle of Part~II is that the two regimes must be handled
separately: under $H_0$ the variances vanish and only the $H_0$-calibrations apply, while under $H_1$ the standardized statistics
and the alert thresholds are valid. Every construction below is
anchored in this distinction.

\section{Part~II: Application to AI drift monitoring}
\label{sec:application}

\subsection{The operational problem}
\label{sec:operational}
The monitoring pipeline has four stages, implemented in the
following sections:
\begin{enumerate}[leftmargin=*]
\item \textbf{Detection} under $H_0$ (Section~\ref{sec:H0}):
primary alarms ($G$-test, KL test) and parallel overlap $H_0$
tests, with the decision rule at level $\alpha$.
\item \textbf{Quantification} under $H_1$ (Section~\ref{sec:H1-quant}):
drift amplitude, $Z$-statistics, power function, alert thresholds
$\tau_\alpha^{(c),D}$ (minimum detectable effects).
\item \textbf{Localization} under $H_1$ (Section~\ref{sec:H1-loc}):
per-category contributions $c_j^{(D)}$, category shares $s_j^{(D)}$,
drift position $\mathcal J^\star_D$.
\item \textbf{Multiplicity control} across features
(Section~\ref{sec:fdr}): Benjamini-Hochberg.
\end{enumerate}

The first stage of the pipeline is detection. We begin with the
$H_0$ regime, where the question is binary - \emph{has the production
distribution moved?} - and where the answer must be calibrated at a
prescribed level $\alpha$. Two families of alarms are available: a
pair of universal alarms ($G$ and its one-sample analogue) that are
locally most powerful, and a pair of overlap-calibrated alarms that
report the measured quantity itself.

\subsection{Under $H_0$: alarm threshold and decision rule}
\label{sec:H0}

\subsubsection{Primary alarms: the $G$-test (two samples) and the
KL test (one sample)}
We first present the two universal alarms. The two-sample $G$-test
of Wilks is the classical likelihood-ratio test for $H_0:\mathbf
p=\mathbf q$; the one-sample KL test is its counterpart when the
reference $\mathbf p$ is fixed and only the production distribution
is estimated.
\begin{theorem}[Wilks \cite{Wilks1938}, two-sample $G$-test]
\label{thm:wilks}
Let $\mathbf p=\mathbf q$, $n/(n+m)\to\lambda\in(0,1)$, and
$\widehat r_j:=(n\widehat p_{n,j}+m\widehat q_{m,j})/(n+m)$. Then
\begin{equation}\label{eq:G}
G:=2\Bigl(n\sum_j\widehat p_{n,j}\log\frac{\widehat p_{n,j}}{\widehat r_j}
+m\sum_j\widehat q_{m,j}\log\frac{\widehat q_{m,j}}{\widehat r_j}\Bigr)
\dto\chi^2_{r-1}.
\end{equation}

\end{theorem}
The two-sample $G$-test assumes that both $\mathbf p$ and $\mathbf
q$ are estimated. In many production deployments, however, the
reference distribution $\mathbf p$ is fixed once and for all at
training time, and only the production distribution $\mathbf q$
moves. The one-sample analogue of Theorem~\ref{thm:wilks} covers
this case.
\begin{theorem}[One-sample $G$-test, equivalently KL test]
\label{thm:KL}
Let $\mathbf q=\mathbf p$ with the reference $\mathbf p$ fixed
(known). Then, as $m\to+\infty$,
\begin{equation}\label{eq:KL}
G_1:=2m\,\mathrm{KL}(\widehat{\mathbf q}_m\,\|\,\mathbf p)
=2m\sum_{j\in S}\widehat q_{m,j}\log\frac{\widehat q_{m,j}}{p_j}
\dto\chi^2_{r-1}.
\end{equation}
\end{theorem}

Theorem~\ref{thm:KL} is the one-sample analogue of
Theorem~\ref{thm:wilks}: it uses the Kullback-Leibler divergence
between the empirical production distribution and the fixed
reference, and it is the classical one-sample $G$-test for
multinomial goodness of fit. In the one-sample configuration
(Example~1, Section~\ref{sec:example1}), it plays the role that
Theorem~\ref{thm:wilks} plays in the two-sample configuration.\\

The $G$-test and the KL test are universal: they do not depend on
the choice of an overlap measure. But a monitoring dashboard that
reports the overlap amplitude $\widehat\Delta_D$ (rather than $G$)
needs the asymptotic distribution under $H_0$ of \emph{that} statistic. The two $H_0$-calibrations of Theorem~\ref{thm:null} provide it.

\subsubsection{Parallel alarms: calibrated tests under $H_0$}
\label{sec:parallel-alarms}

For each measure and configuration, Theorem~\ref{thm:null} gives an
exact asymptotic level-$\alpha$ test under $H_0$. We write
$F_{\chi^2_{r-1}}$ for the cdf of the $\chi^2$ distribution with
$r-1$ degrees of freedom and
$\chi^2_{r-1,1-\alpha}:=F_{\chi^2_{r-1}}^{-1}(1-\alpha)$ for its
$(1-\alpha)$-quantile. For each rule we give (i) the test statistic
$T$ and (ii) the calibrated $p$-value $p:=1-F_{\chi^2_{r-1}}(T)$; the
decision rule is common to all four and is stated once after the list.

\begin{itemize}[leftmargin=*]
\item \emph{Matusita, two samples.}
\[
T_{n,m}^{(\rho)}:=\frac{8nm}{n+m}\bigl(1-\rho(\widehat{\mathbf p}_n,\widehat{\mathbf q}_m)\bigr),
\qquad
p_{n,m}^{(\rho)}:=1-F_{\chi^2_{r-1}}\bigl(T_{n,m}^{(\rho)}\bigr).
\]
\item \emph{Matusita, one sample.}
\[
T_m^{(\rho)}:=8m\bigl(1-\rho(\mathbf p,\widehat{\mathbf q}_m)\bigr),
\qquad
p_m^{(\rho)}:=1-F_{\chi^2_{r-1}}\bigl(T_m^{(\rho)}\bigr).
\]
\item \emph{KL-overlap, two samples.}
\[
T_{n,m}^{(J)}:=\frac{nm}{n+m}\bigl(r-D_J(\widehat{\mathbf p}_n,\widehat{\mathbf q}_m)\bigr),
\qquad
p_{n,m}^{(J)}:=1-F_{\chi^2_{r-1}}\bigl(T_{n,m}^{(J)}\bigr).
\]
\item \emph{KL-overlap, one sample.}
\[
T_m^{(J)}:=m\bigl(r-D_J(\mathbf p,\widehat{\mathbf q}_m)\bigr),
\qquad
p_m^{(J)}:=1-F_{\chi^2_{r-1}}\bigl(T_m^{(J)}\bigr).
\]
\end{itemize}

\emph{Decision rule (common to all four).} Reject $H_0$ (no drift) iff
$p<\alpha$, equivalently $T>\chi^2_{r-1,1-\alpha}$; the two forms are
interchangeable, the $p$-value being used for reporting and for the
multiplicity control of Section~\ref{sec:fdr}, and the critical-value
form being used when $\alpha$ is fixed in advance by the monitoring
policy.

\paragraph{Numerical illustration.}
The numerical values of these $p$-values and the resulting decisions
at the default level $\alpha=0.05$ are collected in
Table~\ref{tab:null-decisions} for the two worked examples and for the
intra-year control scenario of Section~\ref{sec:ex1-control}.

\begin{table}[H]
\centering
\small
\caption{Calibrated $p$-values, critical values and decisions at
$\alpha=0.05$ in the worked examples (including the intra-year control
scenario of Section~\ref{sec:ex1-control}).}
\label{tab:null-decisions}
\begin{tabular}{@{}lccccc@{}}
\toprule
Case  & $T$  & $p$  & $\chi^2_{r-1,0.95}$  & $p <0.05$  & Decision \\
\midrule
Ex.~\ref{sec:example2}, $\rho$, 2S
 & $49.03$  & $4.0\times10^{-7}$  & $18.307$  & yes  & reject $H_0$ \\
Ex.~\ref{sec:example2}, $D_J$, 2S
 & $39.96$  & $1.7\times10^{-5}$  & $18.307$  & yes  & reject $H_0$ \\
Ex.~\ref{sec:example1}, $\rho$, 1S
 & $165.6$  & $\approx 0 $  & $9.488$  & yes  & reject $H_0$ \\
Ex.~\ref{sec:example1}, $D_J$, 1S
 & $115.2$  & $\approx 0 $  & $9.488$  & yes  & reject $H_0$ \\
\midrule
Ex.~\ref{sec:example1}, $\rho$, 1S (control, Q1 vs Q2)
 & $2.4$  & $0.66$  & $9.488$  & no  & do not reject $H_0$ \\
Ex.~\ref{sec:example1}, $D_J$, 1S (control, Q1 vs Q2)
 & $3.0$  & $0.55$  & $9.488$  & no  & do not reject $H_0$ \\
\bottomrule
\end{tabular}
\end{table}

\subsubsection{Universal alarm rule under $H_0$}
\label{sec:universal-alarm}

The tests above are calibrated on the \emph{measured overlap
amplitude}: they are the form a dashboard should report. The
\emph{universal} alarm, which does not depend on the choice of overlap
measure, is Wilks' $G$-test (Theorem~\ref{thm:wilks}, two samples) and
its one-sample analogue (Theorem~\ref{thm:KL}).

\begin{proposition}[Universal alarm trigger]
\label{prop:alarm}
For $\alpha\in(0,1)$, the universal decision rule is:
\begin{itemize}[leftmargin=*]
\item \emph{Two samples:} fire alarm $\iff G>\chi^2_{r-1,1-\alpha}$;
\item \emph{One sample:} fire alarm $\iff G_1>\chi^2_{r-1,1-\alpha}$;
\end{itemize}
with asymptotic level $\alpha$ in each case.
\end{proposition}
\begin{proof}[Proof of Proposition~\ref{prop:alarm}]
The result is a direct consequence of the asymptotic null
distributions of the two universal statistics. 

\emph{Two samples.} By Theorem~\ref{thm:wilks}, under
$H_0:\mathbf p=\mathbf q$ and as $n,m\to\infty$ with
$n/(n+m)\to\lambda\in(0,1)$, the likelihood-ratio statistic $G$ of
\eqref{eq:G} converges in distribution to $\chi^2_{r-1}$. Let
$F_{\chi^2_{r-1}}$ denote the cdf of $\chi^2_{r-1}$ and
$\chi^2_{r-1,1-\alpha}:=F_{\chi^2_{r-1}}^{-1}(1-\alpha)$ its
$(1-\alpha)$-quantile. By definition of the quantile and continuity
of $F_{\chi^2_{r-1}}$,
\[
\Prob\bigl(G>\chi^2_{r-1,1-\alpha}\bigr)
\longrightarrow 1-F_{\chi^2_{r-1}}\bigl(\chi^2_{r-1,1-\alpha}\bigr)
=1-(1-\alpha)=\alpha,
\]
so the rule ``fire alarm iff $G>\chi^2_{r-1,1-\alpha}$'' has
asymptotic level $\alpha$.

\emph{One sample.} By Theorem~\ref{thm:KL}, under
$H_0:\mathbf q=\mathbf p$ with $\mathbf p$ fixed and as $m\to\infty$,
the one-sample statistic $G_1$ of \eqref{eq:KL} converges in
distribution to $\chi^2_{r-1}$. The same argument gives
\[
\Prob\bigl(G_1>\chi^2_{r-1,1-\alpha}\bigr)\longrightarrow\alpha,
\]
so the rule ``fire alarm iff $G_1>\chi^2_{r-1,1-\alpha}$'' has
asymptotic level $\alpha$.
\end{proof}
The thresholds $\chi^2_{r-1,1-\alpha}$ used by the calibrated rules of
Section~\ref{sec:parallel-alarms} and by the universal rule of
Proposition~\ref{prop:alarm} are the same; they are tabulated in
Table~\ref{tab:chi2} for the usual values of $r$ and $\alpha$.

\begin{table}[H]
\centering
\caption{Universal threshold $\chi^2_{r-1,1-\alpha}$.}
\label{tab:chi2}
\begin{tabular}{rcccc}
\toprule
$r$ & $\nu=r-1$ & $\alpha=0.10$ & $\alpha=0.05$ & $\alpha=0.01$ \\
\midrule
3  & 2  & 4.605  & 5.991  & 9.210  \\
5  & 4  & 7.779  & 9.488  & 13.277 \\
10 & 9  & 14.684 & 16.919 & 21.666 \\
20 & 19 & 27.204 & 30.144 & 36.191 \\
\bottomrule
\end{tabular}
\end{table}

\subsubsection{Asymptotic equivalence and complementarity}
\label{sec:equiv}

\begin{remark}[Asymptotic equivalence with the $G$- and KL tests]
\label{rem:equiv-null}
Under $H_0$ and, more generally, under any local alternative
$\mathbf q-\mathbf p=O\bigl((n+m)^{-1/2}\bigr)$, the statistics of
Theorems~\ref{thm:null}, \ref{thm:wilks}, and~\ref{thm:KL} are
asymptotically equivalent. Indeed, with
$\delta_j:=\widehat q_{m,j}-p_j$ and $\sum_j\delta_j=0$, a
second-order expansion gives
\[
2m\,\mathrm{KL}(\widehat{\mathbf q}_m\|\mathbf p)
=m\sum_j\frac{\delta_j^2}{p_j}+o_{\mathbb P}(1),\quad
8m\,(1-\rho)=m\sum_j\frac{\delta_j^2}{p_j}+o_{\mathbb P}(1),\quad
m\,(r-D_J)=m\sum_j\frac{\delta_j^2}{p_j}+o_{\mathbb P}(1),
\]
and the two-sample versions are identical with
$\delta_j:=\widehat q_{m,j}-\widehat p_{n,j}$ and the factor
$nm/(n+m)$ in front. Consequently, all three statistics converge to
the same $\chi^2_{r-1}(\lambda)$ law, with the same noncentrality
$\lambda=\sum_j h_j^2/p_j$ under
$\mathbf q-\mathbf p=\mathbf h/\sqrt m$; they share the same Pitman
efficiency and the same asymptotic local power.
\end{remark}

Asymptotic equivalence does not mean operational redundancy.
Although the three tests share the same null law and the same Pitman
efficiency, they answer different operational questions and they
differ in what they report to the practitioner.

\begin{remark}[Why keep both the universal and the calibrated tests?]
\label{rem:why-both}
By Remark~\ref{rem:equiv-null}, the $G$-test, the KL test, and the
two overlap tests under $H_0$ are asymptotically equivalent under
local alternatives: they share the same null law and the same Pitman
efficiency, so none is statistically superior. Keeping both families
is nevertheless justified on operational grounds.

\emph{Trigger versus report.} The $G$-test (resp.\ $G_1$) is the
\emph{trigger}: it answers the binary question ``should the alarm go
off?'' and, as Wilks' likelihood-ratio test, it is the optimal primary
alarm under $H_0$. Theorem~\ref{thm:null} is the \emph{report}: it
provides a $p$-value attached directly to the measured amplitude
$\widehat\Delta_\rho$ or $\widehat\Delta_{D_J}$, on a bounded and
interpretable scale, and it prepares the per-category localization via
$\Delta_D=\sum_j c_j^{(D)}$.

\emph{Three consequences.} (i) A dashboard that reports
$\widehat\Delta_D$ needs the law under $H_0$ of \emph{that statistic}:
Theorem~\ref{thm:null} provides it, the $G$-test does not. (ii) The
decomposition $\Delta_D=\sum_j c_j^{(D)}$ (Section~\ref{sec:H1-loc})
feeds the drift position $\mathcal J^\star_D$; no analogous
decomposition is available for $G$ or $G_1$. (iii) A disagreement
between the trigger and the report signals a regime where the
$\chi^2_{r-1}$ approximation is fragile, which is itself useful
diagnostic information.
\end{remark}

Detection is only the first stage. Once the alarm has fired, the
practitioner needs to know \emph{how large} the drift is and
\emph{where} it occurs. These two questions are answered under
$H_1$, where the variances $V_1, V_2$ are positive and the
standardized statistics are valid. We begin with quantification, and
address localization in Section~\ref{sec:H1-loc}.
\subsection{Under $H_1$: quantification}
\label{sec:H1-quant}

Having established the $H_0$-calibrated alarm tests that allow us to
\emph{detect} drift under $H_0$, we now turn to the complementary
problem of \emph{quantifying}, \emph{standardizing}, and
\emph{planning} under $H_1$. This subsection addresses four
questions: (i) how to define a $Z$-statistic; (ii) how to estimate
the plug-in variances in each configuration; (iii) how to set the
alert threshold $\tau_\alpha^{(c),D}$ and what it means under
$H_1$; (iv) how to compute the power. A key distinction, from
Remark~\ref{rem:degenerate-H0}, runs through the whole section: the
$Z$-statistics and thresholds below are valid \emph{under $H_1$},
where $V_2>0$, and are \emph{not} valid level-$\alpha$ tests under
$H_0$, where the variance vanishes.

\paragraph{Notation.}
Throughout Part~II, the overlap measure is denoted generically by
$D\in\{\rho,D_J\}$ (where $\rho$ is Matusita's affinity and $D_J$
is the KL-based overlap).  
The configuration is denoted by $c\in\{1S,2S\}$: $c=1S$ for the
one-sample configuration ($\mathbf p$ fixed, $\widehat{\mathbf q}_m$
estimated) and $c=2S$ for the two-sample configuration (both
$\widehat{\mathbf p}_n$ and $\widehat{\mathbf q}_m$ estimated). We
write $Z_{1S}^{(D)}$, $Z_{2S}^{(D)}$ and $\tau_\alpha^{(1S),D}$,
$\tau_\alpha^{(2S),D}$ accordingly. 
 The quantities $V_1$ and $V_2$
of Theorem~\ref{thm:clt} are the two \emph{variance components}
(variance under $\mathbf p$ and under $\mathbf q$).\\

In the sequel, $\Phi$ denotes the cumulative distribution function
(cdf) of the standard normal distribution $\mathcal{N}(0,1)$, and for $\alpha\in (0,1)$, 
$z_{1-\alpha/2} = \Phi^{-1}(1-\alpha/2)$ denotes its quantile of order
$1-\alpha/2$, so that $\Prob(Z > z_{1-\alpha/2}) = \alpha/2$ for
$Z \sim \mathcal{N}(0,1)$.\\

Quantification rests on two objects: the empirical drift amplitude
$\widehat\Delta_D$ (a bounded effect size) and its standardized
version $Z_c^{(D)}$ (a test statistic centered on the signal-to-noise
ratio). To build $Z_c^{(D)}$ we first need the plug-in variances,
which differ between the one-sample and two-sample configurations
because the set of estimated parameters differs.
\subsubsection{Plug-in variances and $Z$-statistics}
\label{sec:quantification}

For $D\in\{\rho,D_J\}$, the plug-in variances are defined
separately in the two configurations, because the set of estimated
parameters differs.

\paragraph{One-sample configuration ($\mathbf p$ fixed, only
$\widehat{\mathbf q}_m$ estimated).}
With $\widehat b_j^{(1)}:=\phi_2^{(1)}(p_j,\widehat q_{m,j})$,
\begin{equation}\label{eq:V2-hat-1}
\widehat V_2^{(1S),D}
:=\sum_{j\in S}\widehat q_{m,j}\bigl(\widehat b_j^{(1)}\bigr)^2
-\Bigl(\sum_{j\in S}\widehat q_{m,j}\,\widehat b_j^{(1)}\Bigr)^2.
\end{equation}

\paragraph{Two-sample configuration (both $\widehat{\mathbf p}_n$
and $\widehat{\mathbf q}_m$ estimated).}
With $\widehat a_j^{(2)}:=\phi_1^{(1)}(\widehat p_{n,j},\widehat q_{m,j})$
and $\widehat b_j^{(2)}:=\phi_2^{(1)}(\widehat p_{n,j},\widehat q_{m,j})$,
\begin{align}
\widehat V_1^{(2S),D}
&:=\sum_{j\in S}\widehat p_{n,j}\bigl(\widehat a_j^{(2)}\bigr)^2
-\Bigl(\sum_{j\in S}\widehat p_{n,j}\,\widehat a_j^{(2)}\Bigr)^2,
\label{eq:V1-hat-2}\\
\widehat V_2^{(2S),D}
&:=\sum_{j\in S}\widehat q_{m,j}\bigl(\widehat b_j^{(2)}\bigr)^2
-\Bigl(\sum_{j\in S}\widehat q_{m,j}\,\widehat b_j^{(2)}\Bigr)^2.
\label{eq:V2-hat-2}
\end{align}
For Matusita, these reduce to the closed form
$\widehat V_2^{(1S),\rho}=\tfrac14(1-\widehat\rho_{\mathbf p,\widehat{\mathbf q}}^2)$
and
$\widehat V_1^{(2S),\rho}=\widehat V_2^{(2S),\rho}=\tfrac14(1-\widehat\rho^2)$.\\

With the plug-in variances in hand, the $Z$-statistic is
straightforward: it is the empirical drift amplitude standardized by
its estimated standard error.

\begin{definition}[$Z$-statistic]
\label{def:Z}
Let $D\in\{\rho,D_J\}$ denote either of the two overlap measures.

\emph{One-sample configuration} ($\mathbf p$ fixed, only
$\widehat{\mathbf q}_m$ estimated). The $Z$-statistic is
\[
Z_{1\mathrm{S}}^{(D)}:=\frac{\sqrt m\,\widehat\Delta_D}{\sqrt{\widehat V_2^{(1\mathrm{S}),D}}},
\]
and $\widehat V_2^{(1\mathrm{S}),D}$ is the plug-in variance \eqref{eq:V2-hat-1}
computed with the known $\mathbf p$.\\

\emph{Two-sample configuration} (both $\widehat{\mathbf p}_n$ and
$\widehat{\mathbf q}_m$ estimated). The $Z$-statistic is
\[
Z_{2\mathrm{S}}^{(D)}:=\Bigl(\frac{nm}{m\widehat V_1^{(2\mathrm{S}),D}+n\widehat V_2^{(2\mathrm{S}),D}}\Bigr)^{1/2}
\widehat\Delta_D,
\]
\\

and $\widehat V_1^{(2S),D}$, $\widehat V_2^{(2S),D}$ are the plug-in
variances \eqref{eq:V1-hat-2}-\eqref{eq:V2-hat-2} computed from both
empirical distributions.
\end{definition}
Note that $D(\widehat{\mathbf p}_n,\widehat{\mathbf p}_n)$ is a known
constant ($1$ for $\rho$, $r$ for $D_J$), so $\widehat\Delta_D$ in the
two-sample configuration is exactly computable from the empirical
\textit{p.m.f.}'s, with no plug-in error at the diagonal.
\begin{remark}[Asymptotic behaviour of the $Z$-statistic]
\label{rem:Z-asymptotic}
Under $H_1$ and the positivity of the corresponding variances, 
Proposition~\ref{prop:Z} shows that $Z_c^{(D)}$ is approximately 
$\mathcal N\bigl(\mathrm{SNR}_c^{(D)},\,1\bigr)$, with the 
signal-to-noise ratio $\mathrm{SNR}_c^{(D)}$ given by \eqref{eq:SNR}. 
This is a property of the $Z$-statistic, not part of its definition; 
it is the object of Proposition~\ref{prop:Z} and is used in 
Section~\ref{sec:power} to derive the power function.
\end{remark}

\begin{proposition}[Asymptotic distribution under $H_1$]
\label{prop:Z}  
Assume $H_1$ holds and the variances $V_2^{(1S)}$, $V_1^{(2S)}$,
$V_2^{(2S)}$ are positive. Then,
for $c\in\{1S,2S\}$, as the sample sizes diverge,
\begin{equation}\label{eq:Z-dist}
Z_c^{(D)}\approx\mathcal N\!\left(\mathrm{SNR}_c^{(D)},\,1\right),
\end{equation}
with
\begin{equation}\label{eq:SNR}
\mathrm{SNR}_{1S}^{(D)}:=\sqrt{\frac{m}{V_2^{(1S)}}}\,\Delta_D,
\qquad
\mathrm{SNR}_{2S}^{(D)}:=\Bigl(\frac{nm}{mV_1^{(2S)}+nV_2^{(2S)}}\Bigr)^{1/2}\Delta_D,
\end{equation}
where $\Delta_D=D(\mathbf p,\mathbf p)-D(\mathbf p,\mathbf q)$ is
the true drift amplitude.
\end{proposition}
 
\begin{proof}
\emph{One sample.} Write
\[
Z_{1S}^{(D)}=\sqrt{\tfrac{m}{\widehat V_2^{(1S),D}}}\,\Delta_D
-\sqrt{\tfrac{m}{\widehat V_2^{(1S),D}}}\bigl(D(\mathbf p,\widehat{\mathbf q}_m)-D(\mathbf p,\mathbf q)\bigr).
\]
The first term converges in probability to $\mathrm{SNR}_{1S}^{(D)}$
(continuous mapping, $\Delta_D$ deterministic); the second term
converges in distribution to $\mathcal N(0,1)$ by
Theorem~\ref{thm:clt}(b) and Slutsky's lemma.\\
\emph{Two samples.} Identical with
$(\widehat{\mathbf p}_n,\widehat{\mathbf q}_m)$ in place of
$(\mathbf p,\widehat{\mathbf q}_m)$, $\widehat V_1^{(2S),D}$ and
$\widehat V_2^{(2S),D}$ in place of $\widehat V_2^{(1S),D}$, and
Theorem~\ref{thm:clt}(c).
\end{proof}

The asymptotic normality of $Z_c^{(D)}$ established in
Proposition~\ref{prop:Z} has two immediate consequences for the
practitioner. The first is a confidence interval for the drift
amplitude: inverting the Gaussian pivot $Z_c^{(D)}$ yields a
Wald-type interval whose length quantifies the precision of the
monitoring and whose position relative to $0$ encodes the statistical
significance of the drift.
\begin{proposition}[Wald-type confidence interval for the drift amplitude]
\label{prop:ci-coverage}
Under $H_1$ and the conditions of Proposition~\ref{prop:Z}, the
asymptotic Wald-type confidence interval for the drift amplitude at
level $1-\alpha$ is
\[
\mathrm{CI}_{1-\alpha}(\Delta_D)
= \Bigl[ \widehat\Delta_D - z_{1-\alpha/2}\,\mathrm{SE}_c^{(D)},\;
        \widehat\Delta_D + z_{1-\alpha/2}\,\mathrm{SE}_c^{(D)} \Bigr]
\cap\,[0,\Delta_D^{\max}],
\]
where $\Delta_\rho^{\max}=1$ and $\Delta_{D_J}^{\max}=r$.
\end{proposition}
\begin{proof}
Under $H_1$, Proposition~\ref{prop:Z} gives
$Z_c^{(D)}=(\widehat\Delta_D-\Delta_D)/\mathrm{SE}_c^{(D)}
\dto\mathcal N(0,1)$. By definition of $z_{1-\alpha/2}
=\Phi^{-1}(1-\alpha/2)$,
$\Prob(-z_{1-\alpha/2}\le Z_c^{(D)}\le z_{1-\alpha/2})\to 1-\alpha$,
which yields the untruncated interval after isolating $\Delta_D$.
The final interval is intersected with the domain
$[0,\Delta_D^{\max}]$ of the drift amplitude
(Proposition~\ref{prop:properties}); the truncation can only increase
the asymptotic coverage, so the level $1-\alpha$ is preserved.
\end{proof}
The second consequence is the behaviour of the Wald interval as a
function of the sample size. Proposition~\ref{prop:ci-coverage}
describes the precision at a fixed $m$; the next proposition collects
the Wald intervals into a band of consistency, whose section at $m$ is
exactly the interval of Proposition~\ref{prop:ci-coverage}, and which
collapses onto the true amplitude $\Delta_D$ as $m\to\infty$.
\begin{proposition}[Band of consistency for the drift amplitude]
\label{prop:consistency-band}
Let $D\in\{\rho,D_J\}$ and $c\in\{1S,2S\}$. Under $H_1$ and the
conditions of Proposition~\ref{prop:Z}, the asymptotic
$(1-\alpha)$ \emph{band of consistency} is
\[
\mathcal{B}_c^{(D)}
=\Bigl\{(m,x)\in\mathbb{N}^*\times[0,\Delta_D^{\max}]:\,
\bigl|x-\Delta_D\bigr|\le z_{1-\alpha/2}\,\mathrm{SE}_c^{(D)}(m)\Bigr\},
\]
with $\Delta_\rho^{\max}=1$ and $\Delta_{D_J}^{\max}=r$, and where
$\mathrm{SE}_c^{(D)}(m)$ is given by
\[
\mathrm{SE}_{1S}^{(D)}(m)=\sqrt{\frac{V_2^{(D)}}{m}},
\qquad
\mathrm{SE}_{2S}^{(D)}(m)=\sqrt{\frac{V_1^{(D)}}{n}+\frac{V_2^{(D)}}{m}}.
\]
The band has the following properties:
\begin{enumerate}[label=(\roman*),leftmargin=*]
\item \emph{Width.} The horizontal section at $m$ has width
\[
L_c^{(D)}(m)=\min\bigl(\Delta_D+z\,\mathrm{SE}_c^{(D)}(m),\,\Delta_D^{\max}\bigr)
-\max\bigl(\Delta_D-z\,\mathrm{SE}_c^{(D)}(m),\,0\bigr),
\]
which equals $2\,z\,\mathrm{SE}_c^{(D)}(m)$ in the non-truncated regime
$z\,\mathrm{SE}_c^{(D)}(m)\le\min(\Delta_D,\Delta_D^{\max}-\Delta_D)$,
and decreases as $1/\sqrt{m}$ there.
\item \emph{Consistency.} As $m\to\infty$, the band collapses onto the
line $x=\Delta_D$, the deterministic counterpart of the SLLN of
Theorem~\ref{thm:slln}.
\item \emph{Link to the Wald interval.} The horizontal section at
$m$, truncated to $[0,\Delta_D^{\max}]$, coincides with the Wald
interval of Proposition~\ref{prop:ci-coverage} (also truncated to
$[0,\Delta_D^{\max}]$) after substituting $\widehat\Delta_D$ for
$\Delta_D$; both share the same truncated width.
\item \emph{Planning by width.} In the non-truncated regime, to
achieve a target width $L^\star$,
$m^\star=4z^2V_2^{(D)}/(L^\star)^2$ (one-sample) or
$m^\star=2z^2(V_1^{(D)}+V_2^{(D)})/(L^\star)^2$ (two-sample, $n=m$).
\end{enumerate}
\end{proposition}
\begin{proof}[Proof of Proposition~\ref{prop:consistency-band}]
Recall $z:=z_{1-\alpha/2}$ and $Z_c^{(D)}=(\widehat\Delta_D-\Delta_D)/\mathrm{SE}_c^{(D)}\dto\mathcal N(0,1)$ under $H_1$.

\emph{(i) Width.} Fix $m$. The horizontal section of $\mathcal{B}_c^{(D)}$ at $m$ is
\[
\bigl[\Delta_D-z\,\mathrm{SE}_c^{(D)}(m),\,\Delta_D+z\,\mathrm{SE}_c^{(D)}(m)\bigr]\cap[0,\Delta_D^{\max}]
=\bigl[\max(\Delta_D-z\,\mathrm{SE}_c^{(D)}(m),0),\;\min(\Delta_D+z\,\mathrm{SE}_c^{(D)}(m),\Delta_D^{\max})\bigr],
\]
whose length is the stated $L_c^{(D)}(m)$. If $z\,\mathrm{SE}_c^{(D)}(m)\le\min(\Delta_D,\Delta_D^{\max}-\Delta_D)$, no truncation occurs and $L_c^{(D)}(m)=2z\,\mathrm{SE}_c^{(D)}(m)$, which is proportional to $m^{-1/2}$ in the one-sample case, and in the balanced two-sample case $n=m$ to $\sqrt{(V_1^{(D)}+V_2^{(D)})/(2m)}$.

\emph{(ii) Consistency.} Since $V_2^{(D)}<\infty$, $\mathrm{SE}_c^{(D)}(m)\to 0$; hence $z\,\mathrm{SE}_c^{(D)}(m)<\min(\Delta_D,\Delta_D^{\max}-\Delta_D)$ for $m$ large enough (because $\Delta_D\in(0,\Delta_D^{\max})$ under $H_1$), so no truncation occurs eventually and the band collapses onto $x=\Delta_D$.

\emph{(iii) Link to Wald.} In the non-truncated regime, the section at $m$ is $[\Delta_D\pm z\,\mathrm{SE}_c^{(D)}]$ and the Wald interval of Proposition~\ref{prop:ci-coverage} is $[\widehat\Delta_D\pm z\,\mathrm{SE}_c^{(D)}]$; both share the width $L_c^{(D)}(m)$. After truncation to $[0,\Delta_D^{\max}]$ and substitution $\widehat\Delta_D\leftrightarrow\Delta_D$, they coincide. At the boundaries, both are truncated the same way, so the link persists.

\emph{(iv) Planning by width.} In the non-truncated regime, setting $L_c^{(D)}(m^\star)=L^\star$ and solving:
\[
2z\sqrt{V_2^{(D)}/m^\star}=L^\star\Longrightarrow m^\star=\frac{4z^2V_2^{(D)}}{(L^\star)^2}
\quad\text{(one-sample)},
\]
\[
2z\sqrt{(V_1^{(D)}+V_2^{(D)})/(2m^\star)}=L^\star\Longrightarrow m^\star=\frac{2z^2(V_1^{(D)}+V_2^{(D)})}{(L^\star)^2}
\quad\text{(two-sample, $n=m$)}.
\]
\end{proof}

\begin{figure}[H]
\centering
\includegraphics[width=1\textwidth]{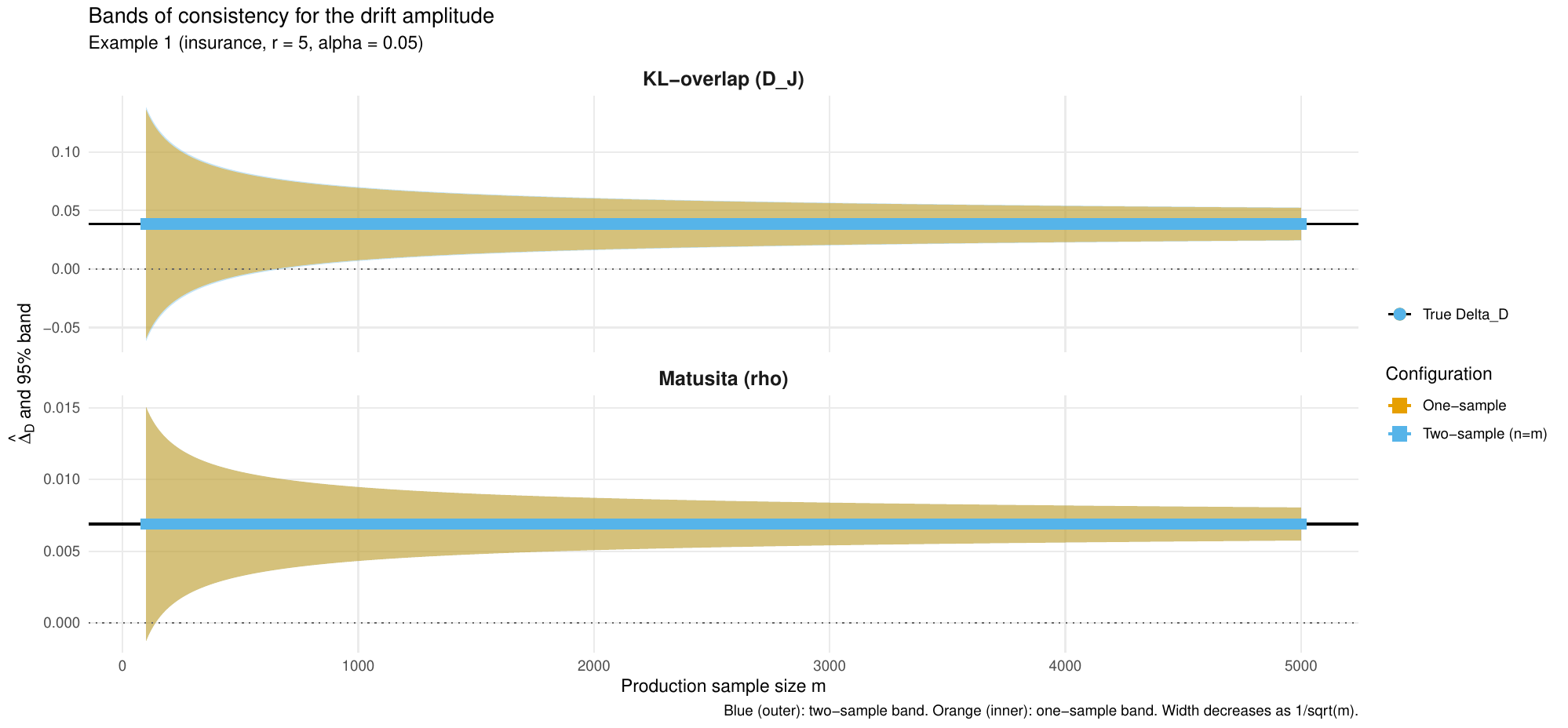}
\caption{Bands of consistency $\mathcal{B}_c^{(D)}(m)$ at level $1-\alpha=0.95$ for the two measures ($\rho$ and $D_J$) and the two configurations (one-sample and two-sample with $n=m$), using the variance components of Example~1 (insurance, $r=5$). The solid horizontal lines represent the true drift amplitudes ($\Delta_\rho=0.0069$ and $\Delta_{D_J}=0.0384$). The shaded regions are the bands; their width decreases as $1/\sqrt{m}$. The horizontal sections at any fixed $m$ correspond to the Wald intervals of Proposition~\ref{prop:ci-coverage}.}
\label{fig:consistency-band}
\end{figure}

\begin{remark}[Graphical reading of the band]
\label{rem:band-reading}
Figure~\ref{fig:consistency-band} displays the bands $\mathcal{B}_c^{(D)}(m)$ for the two measures and the two configurations, using the variance components of Examples~1 and~2. Three readings are immediate:
\begin{itemize}[leftmargin=*]
\item \emph{Vertical comparison (one-sample vs two-sample).} At any $m$, the one-sample band is narrower than the two-sample band: estimating the reference distribution costs precision.
\item \emph{Horizontal comparison ($\rho$ vs $D_J$).} The Matusita band is substantially narrower than the KL-overlap band, reflecting its smaller asymptotic variance.
\item \emph{Operational planning.} The practitioner reads off the $m$ at which the band width drops below a target $L^\star$, or the $m$ at which the band no longer contains $0$ (i.e.\ the drift becomes statistically significant).
\end{itemize}
\end{remark}

\begin{remark}[Operational reading of the interval and the band]
\label{rem:ci-operational}
In applications, the Wald interval of Proposition~\ref{prop:ci-coverage}
is implicitly truncated to $[0,\Delta_D^{\max}]$, so that the reported
interval always stays within the domain of definition of the drift
amplitude ($\Delta_\rho\in[0,1]$ and $\Delta_{D_J}\in[0,r]$ by
Proposition~\ref{prop:properties}). This truncation is inert in the
non-truncated regime $z_{1-\alpha/2}\,\mathrm{SE}_c^{(D)}\le
\min(\Delta_D,\Delta_D^{\max}-\Delta_D)$, which is the regime of
practical interest under $H_1$, and it can only widen the effective
coverage at the boundaries.

Three readings follow directly from the construction.\\
\emph{(i) Test-interval duality.} The interval excludes $0$ if and only if
$|\widehat\Delta_D|>z_{1-\alpha/2}\,\mathrm{SE}_c^{(D)}=\tau_\alpha^{(c),D}$,
the threshold rule of Proposition~\ref{prop:alarm}. This is the Wald test-confidence interval duality.

\emph{(ii) Practical significance.} If the interval lies entirely above
the operational action threshold, the drift is both statistically and
practically significant; if it contains that threshold, the practical
decision remains undetermined at level $1-\alpha$, and additional data
are required.

\emph{(iii) Two planning criteria.} The width-based rule of
Proposition~\ref{prop:consistency-band}(iv) and the power-based rule of
Proposition~\ref{prop:planning} answer two different design questions:
``how precise must the estimate be?'' versus ``how likely am I to
detect the drift?''. They should be reported together, not substituted
for one another.
\end{remark}

The asymptotic distribution under $H_1$ is the central result of
this subsection: $Z_c^{(D)}$ is approximately $\mathcal
N(\mathrm{SNR}_c^{(D)},1)$, where the signal-to-noise ratio
$\mathrm{SNR}_c^{(D)}$ measures how far the true drift amplitude
sits from zero in units of the standard error. From this
distribution, the power of the test follows directly.
\subsubsection{Power function}
\label{sec:power}
\begin{definition}[Power function]
\label{def:power}
For $\alpha\in(0,1)$, the \emph{power function at level $\alpha$} of
the test based on $Z_c^{(D)}$ is
\[
\beta_c^{(D)}(\Delta_D;\alpha)
:=\Prob_{(\mathbf p,\mathbf q)}\bigl(|Z_c^{(D)}|>z_{1-\alpha/2}\bigr),
\]
where the probability is computed under an alternative $(\mathbf p,\mathbf q)$
with drift amplitude $\Delta_D>0$.
\end{definition}

\begin{remark}[On the meaning of the power function]
\label{rem:power-meaning}
Three clarifications are in order.

\emph{(i) The power function is a property of the rule \emph{under
$H_1$ only}}: it answers the question ``given that drift is present
with amplitude $\Delta_D$, what is the probability that the threshold
is exceeded?''\\
The threshold rule is not a level-$\alpha$ test under $H_0$.\\
\emph{(ii) $H_1$ is composite, so the power depends on the
alternative.} The probability $\Prob(|Z_c^{(D)}|>z_{1-\alpha/2})$
requires a specific alternative $(\mathbf p,\mathbf q)$, not just the
statement $\mathbf q\neq\mathbf p$. The parametrization by $\Delta_D$
is natural because, for Matusita, the asymptotic variance
$V_2^{(\rho)}=\tfrac14\Delta_\rho(2-\Delta_\rho)$ depends on
$(\mathbf p,\mathbf q)$ only through $\Delta_\rho$, so the power is
truly a function of $\Delta_\rho$. For the KL-overlap, the variances
$V_1^{(J)},V_2^{(J)}$ depend on the full pair $(\mathbf p,\mathbf q)$,
so the power depends on the direction of $\mathbf q$ relative to
$\mathbf p$ and not only on $\Delta_{D_J}$; the notation
$\beta_c^{(J)}(\Delta_{D_J},\alpha)$ is a shorthand for the power at a
representative alternative with that drift amplitude.

\emph{(iii) The exact power differs from the asymptotic power.} The
exact power requires the finite-sample distribution of
$Z_c^{(D)}$, which is not available in closed form; the asymptotic
power of Proposition~\ref{prop:power},
$\Phi(\mathrm{SNR}-z_{1-\alpha/2})+\Phi(-\mathrm{SNR}-z_{1-\alpha/2})$,
is its limit as the sample sizes diverge. All numerical values
reported in Section~\ref{sec:simulation} use the asymptotic
approximation.
\end{remark}

\begin{proposition}[Power function]
\label{prop:power}
Under $H_1$ and Proposition~\ref{prop:Z},
\begin{equation}\label{eq:power}
\beta_c^{(D)}(\Delta_D;\alpha)
=\Phi\bigl(\mathrm{SNR}_c^{(D)}-z_{1-\alpha/2}\bigr)
+\Phi\bigl(-\mathrm{SNR}_c^{(D)}-z_{1-\alpha/2}\bigr)+o(1).
\end{equation}
\end{proposition}
\begin{proof}
By Proposition~\ref{prop:Z},
$Z_c^{(D)}\dto\mathcal N(\mathrm{SNR}_c^{(D)},1)$. Using
$\Phi(-x)=1-\Phi(x)$,
\[
\beta_c^{(D)}(\Delta_D;\alpha)
=\Prob\bigl(Z_c^{(D)}>z_{1-\alpha/2}\bigr)
+\Prob\bigl(Z_c^{(D)}<-z_{1-\alpha/2}\bigr),
\]
which equals \eqref{eq:power} by continuity of $\Phi$.
\end{proof}
The following properties of the power function, which follow directly
from its Gaussian form \eqref{eq:power}, make the alert threshold
$\tau_\alpha^{(c),D}$ interpretable as a minimum detectable effect.
\begin{proposition}[Properties of the power function]
\label{prop:power-properties}
Fix $\alpha\in(0,1)$. The power function $\beta_c^{(D)}(\cdot\,;\alpha)$
of Definition~\ref{def:power} satisfies the following four properties.
\begin{enumerate}[label=(\roman*),leftmargin=*]
\item \emph{Monotonicity in the signal-to-noise ratio.} Viewed as a
function of $\mathrm{SNR}_c^{(D)}=\Delta_D/\mathrm{SE}_c^{(D)}$, the
power $\beta_c^{(D)}(\Delta_D;\alpha)$ is strictly increasing on
$(0,\infty)$. For Matusita's affinity, $\mathrm{SNR}_c^{(\rho)}$ is
itself strictly increasing in $\Delta_\rho$ on $(0,1)$, so
$\Delta_\rho\mapsto\beta_c^{(\rho)}(\Delta_\rho;\alpha)$ is strictly
increasing on $(0,1)$.
\item \emph{Level at the null.} As $\Delta_D\downarrow 0$,
$\beta_c^{(D)}(\Delta_D;\alpha)\to\alpha$.
\item \emph{Power at the alert threshold.}
$\beta_c^{(D)}\bigl(\tau_\alpha^{(c),D};\alpha\bigr)
=\tfrac12+\Phi(-2z_{1-\alpha/2})\approx\tfrac12$,
since $\mathrm{SNR}_c^{(D)}=z_{1-\alpha/2}$ at the threshold.
\item \emph{Consistency.} For every fixed
$\Delta_D\in(0,\Delta_D^{\max})$, $\beta_c^{(D)}(\Delta_D;\alpha)\to 1$
as $n,m\to\infty$ (equivalently as $\mathrm{SE}_c^{(D)}\to 0$); the
convergence is uniform in $\Delta_D$ over compact subsets of
$(0,\Delta_D^{\max})$.
\end{enumerate}
\end{proposition}

The proof is given in Appendix~\ref{app:power-properties-proof}.

\begin{remark}[Operational meaning of the threshold]
\label{rem:tau-operational}
By property (iii) of Proposition~\ref{prop:power-properties}, the alert threshold $\tau_\alpha^{(c),D}$ is a \emph{minimum detectable effect at power $1/2$}, not at power $1-\alpha$. For a target power $\beta^\star\in(1/2,1)$, the corresponding minimum detectable effect is
$$\tau_{\alpha,\beta^\star}^{(c),D}
=(z_{1-\alpha/2}+z_{\beta^\star})\,\mathrm{SE}_c^{(D)}
=\frac{z_{1-\alpha/2}+z_{\beta^\star}}{z_{1-\alpha/2}}\,\tau_\alpha^{(c),D}.$$
For $\beta^\star > 1/2$, the second Gaussian term is negligible, so
$\beta_c^{(D)}(\Delta_D;\alpha) \approx \Phi(\mathrm{SNR} - z_{1-\alpha/2})$.
Setting this equal to $\beta^\star$ and solving for $\Delta_D$ gives
the stated minimum detectable effect; the approximation is accurate
for the usual values $\alpha = 0.05$, $\beta^\star \in [0.80, 0.95]$,
and it under-estimates $\beta^\star$ only when $\beta^\star$ is close
to $1/2$.
\end{remark}

The power analysis makes the meaning of the threshold explicit: the
alert threshold $\tau_\alpha^{(c),D}$ of the next subsection is
precisely the minimum detectable effect at power $1/2$. We now state
this threshold, give its closed form for each measure and
configuration, and reiterate that it is valid only under $H_1$.
\subsubsection{Alert thresholds and decision rule under $H_1$}
\label{sec:tau-H1}
\begin{definition}[Alert threshold]
\label{def:tau}
For $\alpha\in(0,1)$, the \emph{estimated standard errors} of the
drift amplitude are
\[
\mathrm{SE}_{1\mathrm{S}}^{(D)}:=\sqrt{\widehat V_2^{(1\mathrm{S}),D}/m},
\qquad
\mathrm{SE}_{2\mathrm{S}}^{(D)}
:=\sqrt{\frac{m\widehat V_1^{(2\mathrm{S}),D}+n\widehat V_2^{(2\mathrm{S}),D}}{nm}},
\]
where $\widehat V_2^{(1S),D}$ is given by \eqref{eq:V2-hat-1} and
$\widehat V_1^{(2S),D}, \widehat V_2^{(2S),D}$ by
\eqref{eq:V1-hat-2}-\eqref{eq:V2-hat-2}. The \emph{alert thresholds}
are
\begin{equation}\label{eq:tau}
\tau_\alpha^{(1\mathrm{S}),D}
:=z_{1-\alpha/2}\,\mathrm{SE}_{1\mathrm{S}}^{(D)},
\qquad
\tau_\alpha^{(2\mathrm{S}),D}
:=z_{1-\alpha/2}\,\mathrm{SE}_{2\mathrm{S}}^{(D)}.
\end{equation}
We write $\tau_\alpha^{(c),D}$ for either configuration.
\end{definition}
\begin{remark}[Link with the population standard errors]
\label{rem:tau-population-link}
The standard errors $\mathrm{SE}_c^{(D)}$ of
Definition~\ref{def:tau} are the plug-in counterparts of the
\emph{population} standard errors
\[
\mathrm{SE}_{1S}^{(D)}(m)=\sqrt{V_2^{(D)}/m},
\qquad
\mathrm{SE}_{2S}^{(D)}(m)=\sqrt{V_1^{(D)}/n+V_2^{(D)}/m}
\]
used in Proposition~\ref{prop:consistency-band} to define the band of
consistency. The two differ only by the substitution of the estimated
variances $\widehat V_k^{(D)}$ for the true variances $V_k^{(D)}$. By
Slutsky's lemma, this substitution is asymptotically negligible: the
asymptotic normal law of $Z_c^{(D)}$ and the Wald coverage of
Proposition~\ref{prop:ci-coverage} hold with either version, and the
numerical values reported in Section~\ref{sec:simulation} use the
population versions because the reference distribution is treated as
known in the worked examples.
\end{remark}

\begin{remark}[Meaning of the threshold under $H_1$]
\label{rem:tau-meaning}
By Proposition~\ref{prop:Z}, under $H_1$,
$Z_c^{(D)}\approx\mathcal N(\mathrm{SNR}_c^{(D)},1)$ with
$\mathrm{SNR}_c^{(D)}=\Delta_D/\mathrm{SE}_c^{(D)}$. The decision
rule $|Z_c^{(D)}|>z_{1-\alpha/2}$ is equivalent to
$\widehat\Delta_D>\tau_\alpha^{(c),D}$, and by
Proposition~\ref{prop:power-properties} the threshold
$\tau_\alpha^{(c),D}$ is a \emph{minimum detectable effect}: any
drift amplitude at least as large as $\tau_\alpha^{(c),D}$ is
detected with power at least $\approx 1/2$, and the power increases
monotonically with $\Delta_D/\mathrm{SE}_c^{(D)}$.

\textbf{This threshold is not a valid level-$\alpha$ test under
$H_0$}: by Remark~\ref{rem:degenerate-H0}, $V_1=V_2=0$ under
$H_0$, so $\widehat V_1^{(2S),D}$, $\widehat V_2^{(1S),D}$,
$\widehat V_2^{(2S),D}$ converge to $0$, the standardizers are
$0/0$, and $|Z_c^{(D)}|>z_{1-\alpha/2}$ does not have level
$\alpha$. Under $H_0$, use the $G$-test
(Theorem~\ref{thm:wilks}), the KL test (Theorem~\ref{thm:KL}), or
the overlap null tests (Theorem~\ref{thm:null}).

\textbf{Practical consequence.} In deployment: (i) use the $G$-test,
KL test, or overlap null tests as the \emph{primary alarm} under
$H_0$; (ii) use $Z_c^{(D)}$ and $\tau_\alpha^{(c),D}$ as
\emph{effect-size reporting and power analysis} under $H_1$. The
two roles are complementary and must not be conflated.
\end{remark}
\begin{corollary}[Explicit alert thresholds]
\label{cor:explicit-thresholds}
Under $H_1$ and the conditions of Proposition~\ref{prop:Z}, the alert
thresholds $\tau_\alpha^{(c),D}$ of Definition~\ref{def:tau} take the
following closed forms.
\begin{enumerate}[label=(\roman*),leftmargin=*]
\item Matusita, one-sample:
\[
\tau_\alpha^{(1S),\rho}
=z_{1-\alpha/2}\sqrt{\frac{1-\widehat\rho_{\mathbf p,\widehat{\mathbf q}}^2}{4m}}.
\]
\item Matusita, two-sample:
\[
\tau_\alpha^{(2S),\rho}
=z_{1-\alpha/2}\sqrt{\frac{(1-\widehat\rho^2)(n+m)}{4nm}}.
\]
\item KL-overlap, one-sample:
\[
\tau_\alpha^{(1S),J}
=z_{1-\alpha/2}\sqrt{\frac{\widehat V_2^{(1S),J}}{m}}.
\]
\item KL-overlap, two-sample:
\[
\tau_\alpha^{(2S),J}
=z_{1-\alpha/2}\sqrt{\frac{m\widehat V_1^{(2S),J}+n\widehat V_2^{(2S),J}}{nm}}.
\]
\end{enumerate}
\end{corollary}
\begin{proof}
Each formula follows by substituting the measure-specific plug-in
variances \eqref{eq:V2-hat-1} and \eqref{eq:V1-hat-2}-\eqref{eq:V2-hat-2}
into Definition~\ref{def:tau}; the full derivation is given in
Appendix~\ref{explicit}.
\end{proof}

\begin{table}[H]
\centering
\small
\caption{Typical levels $\alpha$ and their associated standard normal
quantiles $z_{1-\alpha/2}$.}
\label{tab:alpha-values}
\begin{tabular}{@{}lcc@{}}
\toprule
Level $\alpha$ & Use case & $z_{1-\alpha/2}$ \\
\midrule
$0.10$ & Exploratory screening & $1.645$ \\
$0.05$ & Default (recommended) & $1.960$ \\
$0.01$ & High-stakes decisions & $2.576$ \\
\bottomrule
\end{tabular}
\end{table}

Beyond its role in reporting, the power function \eqref{eq:power} 
can be inverted to produce an operational planning rule: given the 
target power $\beta^\star\in(\alpha,1)$, the variance components 
$V_1^{(D)}, V_2^{(D)}$ and a drift amplitude $\Delta_D$ that one wants 
to detect, the rule prescribes the minimum production sample size 
$m$ (for a given reference size $n$) at which the threshold test 
attains power $\beta^\star$.
\begin{proposition}[Two-sample planning]
\label{prop:planning}
For target power $\beta^\star\in(\alpha,1)$ and
$c=z_{1-\alpha/2}+z_{\beta^\star}$, if
$n\Delta_D^2>c^2V_1^{(D)}$, then
$m\gtrsim c^2nV_2^{(D)}/(n\Delta_D^2-c^2V_1^{(D)})$ attains power
$\ge\beta^\star$.
\end{proposition}
\begin{proof}
$\beta^{(2S)}\ge\beta^\star\iff\mathrm{SNR}^{(2S)}\ge c$ (to leading
order). Squaring $\mathrm{SNR}^{(2S)}=\sqrt{nm}\Delta_D/\sqrt{mV_1^{(D)}+nV_2^{(D)}}$
gives $nm\Delta_D^2\ge c^2(mV_1^{(D)}+nV_2^{(D)})$, i.e.\
$m(n\Delta_D^2-c^2V_1^{(D)})\ge c^2nV_2^{(D)}$; divide by the
positive bracket.
\end{proof}

The individual pieces of Part~II(a)-(b) have now been stated. To
make them usable at a glance, we collect all formulas for each
measure and each configuration in a single pair of summary tables,
which serve as the reference for the simulation study and for
operational deployment.
\subsubsection{Summary tables: complete drift-control toolkit}
\label{sec:toolkit}

\begin{table}[H]
\centering
\footnotesize
\renewcommand{\arraystretch}{1.4}
\caption{Drift-control toolkit for \textbf{Matusita's affinity} $\rho$.
One-sample: $\mathbf p$ fixed, $\widehat{\mathbf q}_m$ estimated.
Two-sample: both estimated. Notation:
$\widehat\rho_{\mathbf p,\widehat{\mathbf q}}=\sum_j\sqrt{p_j\widehat q_{m,j}}$
and $\widehat\rho=\sum_j\sqrt{\widehat p_{n,j}\widehat q_{m,j}}$.}
\label{tab:drift-control-matusita}
\begin{tabular}{@{}p{4.0cm} p{5.2cm} p{5.2cm}@{}}
\toprule
Quantity & One-sample & Two-sample \\
\midrule
Measured value $\widehat D$
& $\widehat\rho_{\mathbf p,\widehat{\mathbf q}}$ & $\widehat\rho$ \\
Drift amplitude $\widehat\Delta_\rho$
& $1-\widehat\rho_{\mathbf p,\widehat{\mathbf q}}$ & $1-\widehat\rho$ \\
Plug-in variance
& $\widehat V_2^{(1S),\rho}=\tfrac14(1-\widehat\rho_{\mathbf p,\widehat{\mathbf q}}^{2})$
& $\widehat V_1^{(2S),\rho}=\widehat V_2^{(2S),\rho}=\tfrac14(1-\widehat\rho^{2})$ \\
Standard error
& $\sqrt{(1-\widehat\rho_{\mathbf p,\widehat{\mathbf q}}^{2})/(4m)}$
& $\sqrt{(1-\widehat\rho^{2})(n+m)/(4nm)}$ \\
$Z$-statistic under $H_1$
& $\widehat\Delta_\rho/\mathrm{SE}$ & $\widehat\Delta_\rho/\mathrm{SE}$ \\
Threshold $\tau_\alpha^{(c),\rho}$ under $H_1$
& $z_{1-\alpha/2}\sqrt{(1-\widehat\rho_{\mathbf p,\widehat{\mathbf q}}^{2})/(4m)}$
& $z_{1-\alpha/2}\sqrt{(1-\widehat\rho^{2})(n+m)/(4nm)}$ \\
Asymptotic statistic under $H_0$
& $8m(1-\widehat\rho_{\mathbf p,\widehat{\mathbf q}})$
& $\tfrac{8nm}{n+m}(1-\widehat\rho)$ \\
Asymptotic limit under $H_0$
& $\chi^{2}_{r-1}$ & $\chi^{2}_{r-1}$ \\
Contribution $c_j^{(\rho)}$
& $\tfrac12(\sqrt{p_j}-\sqrt{\widehat q_{m,j}})^2$
& $\tfrac12(\sqrt{\widehat p_{n,j}}-\sqrt{\widehat q_{m,j}})^2$ \\
Share $s_j^{(\rho)}$
& $c_j^{(\rho)}/\widehat\Delta_\rho$ & $c_j^{(\rho)}/\widehat\Delta_\rho$ \\
Drift position $\mathcal J^\star_\rho$
& $\{j:s_j^{(\rho)}>2/r\}$ & $\{j:s_j^{(\rho)}>2/r\}$ \\
\bottomrule
\end{tabular}
\end{table}

\begin{table}[H]
\centering
\footnotesize
\renewcommand{\arraystretch}{1.4}
\caption{Drift-control toolkit for the \textbf{KL-based overlap} $D_J$.
Notation: \\
$\widehat g_j^{(1S)}:=1+(p_j-\widehat q_{m,j})\log(p_j/\widehat q_{m,j}),$ 
$ \widehat g_j:=1+(\widehat p_{n,j}-\widehat q_{m,j})\log(\widehat p_{n,j}/\widehat q_{m,j}),$ $\widehat D_J^{(1S)}:=\sum_j 1/\widehat g_j^{(1S)},\qquad \widehat D_J:=\sum_j 1/\widehat g_j.$
 The plug-in variances are
computed from \eqref{eq:V2-hat-1} and \eqref{eq:V1-hat-2}-\eqref{eq:V2-hat-2}.}
\label{tab:drift-control-kl}
\begin{tabular}{@{}p{4.0cm} p{5.2cm} p{5.2cm}@{}}
\toprule
Quantity & One-sample & Two-sample \\
\midrule
Measured value $\widehat D$
& $\widehat D_J^{(1S)}$ & $\widehat D_J$ \\
Drift amplitude $\widehat\Delta_{D_J}$
& $r-\widehat D_J^{(1S)}$ & $r-\widehat D_J$ \\
Plug-in variance
& $\widehat V_2^{(1S),J}$, $p_j$ known & $\widehat V_1^{(2S),J},\widehat V_2^{(2S),J}$ \\
Standard error
& $\sqrt{\widehat V_2^{(1S),J}/m}$
& $\sqrt{(m\widehat V_1^{(2S),J}+n\widehat V_2^{(2S),J})/(nm)}$ \\
$Z$-statistic under $H_1$
& $\widehat\Delta_{D_J}/\mathrm{SE}$ & $\widehat\Delta_{D_J}/\mathrm{SE}$ \\
Threshold $\tau_\alpha^{(c),J}$ under $H_1$
& $z_{1-\alpha/2}\sqrt{\widehat V_2^{(1S),J}/m}$
& $z_{1-\alpha/2}\sqrt{(m\widehat V_1^{(2S),J}+n\widehat V_2^{(2S),J})/(nm)}$ \\
Asymptotic statistic under $H_0$
& $m(r-\widehat D_J^{(1S)})$ & $\tfrac{nm}{n+m}(r-\widehat D_J)$ \\
Asymptotic limit under $H_0$
& $\chi^{2}_{r-1}$ & $\chi^{2}_{r-1}$ \\
Contribution $c_j^{(J)}$
& $1-1/\widehat g_j^{(1S)}$ & $1-1/\widehat g_j$ \\
Share $s_j^{(J)}$
& $c_j^{(J)}/\widehat\Delta_{D_J}$ & $c_j^{(J)}/\widehat\Delta_{D_J}$ \\
Drift position $\mathcal J^\star_J$
& $\{j:s_j^{(J)}>2/r\}$ & $\{j:s_j^{(J)}>2/r\}$ \\
\bottomrule
\end{tabular}
\end{table}
Quantification answers \emph{how much} the production has moved. It
does not answer \emph{where}. The next subsection addresses the
localization question by decomposing the drift amplitude across
categories and by defining the drift position $\mathcal J^\star_D$.
\subsection{Under $H_1$: localization}
\label{sec:H1-loc}

\subsubsection{Per-category contributions}
The drift amplitude $\Delta_D$ is a single number, but it is built
from per-category contributions. We first make this decomposition
explicit for each measure, then show that it is exact (the
contributions sum to $\Delta_D$ without remainder) and that it
supports the operational reading of the drift.

\begin{definition}[Per-category contribution and absolute share]
\label{def:contributions}
Let $D\in\{\rho,D_J\}$ denote either of the two overlap measures. 
The \emph{per-category contribution} of category $c_j$, $j\in S$, is 
defined as follows:
\begin{itemize}[leftmargin=*]
\item for Matusita's affinity ($D=\rho$),
\[
c_j^{(\rho)}:=\tfrac12\bigl(\sqrt{p_j}-\sqrt{q_j}\bigr)^2;
\]
\item for the KL-overlap ($D=D_J$),
\[
c_j^{(J)}:=\frac{(p_j-q_j)\log(p_j/q_j)}{1+(p_j-q_j)\log(p_j/q_j)}.
\]
\end{itemize}
The \emph{absolute share} of category $c_j$ is then defined as
\begin{equation}\label{absolute_share}
s_j^{(D)}:=\frac{c_j^{(D)}}{\Delta_D}\in[0,1],
\qquad j\in S,
\end{equation}
where $\Delta_D=D(\mathbf p,\mathbf p)-D(\mathbf p,\mathbf q)$ is the 
drift amplitude of Definition~\ref{def:amplitude}. 
\end{definition}The share 
$s_j^{(D)}$ measures the fraction of the total drift amplitude carried 
by category $c_j$, irrespective of the direction of the change.

\begin{remark}[Contributions, Shares, and Drift Position are distinct notions]
\label{rem:distinction}
It is essential to distinguish three related but conceptually
different quantities. \\ (i) The \emph{category contribution}
$c_j^{(D)}$ measures the absolute amount of drift amplitude
attributable to the category $c_j$. \\
(ii) The \emph{category share}
$s_j^{(D)}$ normalizes this contribution by the total drift
amplitude, making it comparable across monitoring windows and drift
magnitudes.\\ (iii) The \emph{drift position} $\mathcal J^\star_D$ (see Definition \ref{def:position}) is
the subset of categories selected by the operational threshold
$\gamma$.\\

 These three notions are not synonymous. In particular, a
category can have a strictly positive contribution ($c_j^{(D)}>0$)
without belonging to the drift position, if its share falls below
$\gamma$. Conversely, belonging to the drift position signifies an
operational priority for the practitioner; it does not imply that
the category's individual change is statistically significant in a
standalone hypothesis test. The drift position is a descriptive
decision rule derived from the decomposition, not a confirmatory
test.
\end{remark}

\begin{proposition}[Decomposition identities]
\label{prop:decomp}
$\sum_jc_j^{(\rho)}=1-\rho=\Delta_\rho$; $\sum_jc_j^{(J)}=r-D_J=\Delta_J$.
\end{proposition}
\begin{proof}
Matusita: $1-\rho=\tfrac12\sum_j(\sqrt{p_j}-\sqrt{q_j})^2$ by the
Hellinger identity. KL-overlap:
$c_j^{(J)}=1-1/g_j$ with $g_j=1+(p_j-q_j)\log(p_j/q_j)$, summing to
$r-D_J$.
\end{proof}
The decomposition identities show that the per-category shares
$s_j^{(D)}$ are a genuine partition of the total drift amplitude.
The next step is to turn these shares into an operational
shortlist: which categories merit retraining, and which merely
suggest refreshing the reference?
\subsubsection{Drift position}

\begin{definition}[Drift position]
\label{def:position}
Let $D\in\{\rho,D_J\}$ and let $\gamma\in(0,1)$ be a threshold 
(default value $\gamma=2/r$). The \emph{drift position} associated 
with measure $D$ is the subset of categories
\[
\mathcal J^\star_D:=\bigl\{c_j,j\in S\ \  \text{such that}\ \  s_j^{(D)}>\gamma\bigr\},
\]
where $s_j^{(D)}$ is the absolute share of category $c_j$ defined by \eqref{absolute_share}. 
\end{definition}Equivalently, $\mathcal J^\star_D$ 
collects the categories whose share of the total drift amplitude 
exceeds the threshold $\gamma$; the default $\gamma=2/r$ corresponds 
to twice the share that a category would carry under a perfectly 
diffuse drift, so that $\mathcal J^\star_D$ retains only the 
categories that contribute disproportionately to the drift.

\begin{remark}[Operational reading]
\label{rem:position-read}
Categories in $\mathcal J^\star_D$ are priorities for retraining.
Categories with $s_j^{(D)}\approx 1/r$ (diffuse drift) suggest
refreshing the reference. The direction of the change is read from
the sign of $q_j-p_j$.
\end{remark}
The pipeline developed so far operates on a single feature at a
time. In production, a monitoring system typically tracks $K$
features simultaneously (for example $K$ prompt categories, or $K$
transaction types), and the multiplicity of tests inflates the
false-positive rate. The next subsection controls this inflation via
the Benjamini-Hochberg procedure.
\subsection{Multiple testing control}
\label{sec:fdr}

The pipeline developed so far tests one feature at a time. In
production, a dashboard monitors $K$ features simultaneously (for
example $K$ prompt categories, $K$ transaction types, or $K$ voting
blocs), and the multiplicity of the tests inflates the false-positive
rate: under the global null, $K$ independent tests at level $\alpha$
produce on average $\alpha K$ false alarms, which is unacceptable for
$K$ of the order of $5$ to $25$.

\paragraph{Calibrated $p$-values.}
The input to any multiplicity procedure is a family of $p$-values
that are individually valid under $H_0$. In this paper, these
$p$-values are supplied by Theorem~\ref{thm:null} (the
$\chi^2_{r-1}$ calibrations of the two overlap measures), or,
equivalently by Remark~\ref{rem:equiv-null}, by the $G$-test
(Theorem~\ref{thm:wilks}) in the two-sample configuration and by the
KL test (Theorem~\ref{thm:KL}) in the one-sample configuration. The
monitor therefore does not need a new test for the multi-feature
setting: it only needs a multiplicity rule applied to the calibrated
$p$-values of the features.

\paragraph{FWER versus FDR.}
We formalise the two error criteria used in the multiplicity control
of the pipeline. The \emph{family-wise error rate} (FWER) is the
probability of at least one false rejection,
$\mathrm{FWER}:=\Prob(V\ge 1)$, where $V$ is the number of rejected
true nulls; it is controlled at level $\alpha$ by the Bonferroni rule
\cite{Bonferroni1936}, which tests each feature at $\alpha/K$. The
\emph{false discovery rate} (FDR) is the expected proportion of false
rejections among the rejections,
$\mathrm{FDR}:=\mathbb E[V/\max(R,1)]$, where $R$ is the total number
of rejections. FDR control is less stringent than FWER control and is
uniformly more powerful under independence, which is why it is the
criterion adopted here: a dashboard may tolerate a controlled fraction
of false alarms among the features it flags, provided the fraction
itself stays below $\alpha$.

\paragraph{Benjamini-Hochberg.}
For $K$ features with ordered $p$-values
$p_{(1)}\le\dots\le p_{(K)}$, the Benjamini-Hochberg procedure
\cite{Benjamini1995} rejects $H_{(1)},\dots,H_{(k^\star)}$ with
\[
k^\star:=\max\Bigl\{k\in\{0,\dots,K\}:p_{(k)}\le\frac{k}{K}\alpha\Bigr\},
\]
with the convention $k^\star=0$ if no such $k$ exists. The procedure is
\emph{step-up}: once the largest satisfying rank $k^\star$ has been
found, all hypotheses of rank $1,\dots,k^\star$ are rejected, including
those whose $p$-value exceeds the threshold $k\alpha/K$ for their own
rank. This is what gives BH its power advantage over Bonferroni, which
applies the same threshold $\alpha/K$ to every test and therefore
cannot benefit from the evidence accumulated across ranks.

The guarantee is $\mathrm{FDR}\le\alpha$, i.e.\ the expected proportion
of false discoveries among the rejections is at most $\alpha$. It is
\emph{not} a guarantee that every rejected hypothesis is true, nor a
bound on the probability of at least one false rejection. Under
independence, and more generally under positive regression dependence
on the subset (PRDS) of the true null $p$-values
\cite{BenjaminiYekutieli2001}, the procedure controls the FDR at level
$\alpha$. When the dependence structure is unknown or adverse, the
Benjamini-Yekutieli correction \cite{BenjaminiYekutieli2001} replaces
$\alpha$ by $\alpha/\sum_{k=1}^K 1/k$ and controls the FDR under
arbitrary dependence, at the cost of some power.

Operationally, the input $p$-values are the calibrated $p$-values of
Section~\ref{sec:parallel-alarms}, and the output is a shortlist of
$k^\star$ features to investigate, with a controlled expected
proportion of false alarms. We recommend reporting both the
uncorrected calibrated $p$-value (for the magnitude) and the BH
shortlist (for the decision), so that the practitioner can see which
features are significant before and after correction.

\paragraph{Scope and caveats.}
The procedure is descriptive in the same sense as the drift position
of Section~\ref{sec:H1-loc}: it returns a shortlist of features to
investigate, not a confirmatory statement about each feature. The
FDR guarantee is exact for the sampling component captured by
Theorem~\ref{thm:null}, and it inherits the caveats stated in the
worked examples (category definition, house effects, measurement
error beyond the multinomial model). In deployment, we recommend
reporting both the uncorrected calibrated $p$-value (for the
magnitude) and the BH-adjusted $p$-value (for the shortlist), so
that the practitioner can see which features are significant before
and after correction.\\

The theoretical construction of Part~II is now complete:
detection under $H_0$, quantification and localization under $H_1$,
and multiplicity control across features. The next section exercises
the entire pipeline on two worked examples drawn from operational
monitoring settings: an automobile-insurance claims problem, treated
first in the one-sample and then in the two-sample configuration, and
a political-polling problem built from the May~2026 and August~2026
Ifop voting-intention surveys. Both examples apply the two overlap
measures, $\rho$ and $D_J$, to the same data, so that their agreement
and their differences can be read off directly rather than inferred
from separate studies.

\section{Simulation study: two worked examples}
\label{sec:simulation}

This section illustrates the complete operational chain of Part~II on two production scenarios drawn from the insurance and political-polling sectors, one for each overlap measure.
Example~\ref{sec:example1} is an insurance problem with \(r=5\) automobile guarantees, treated first in the one-sample configuration (a frozen reference portfolio, only the current portfolio is estimated), then in the two-sample configuration (two consecutive portfolios are compared); it exercises both Matusita’s affinity \(\rho\) and the KL-overlap \(D_J\).
Example~\ref{sec:example2} is a two-sample problem built from the Ifop voting-intention surveys of May~2026 and August~2026 for the 2027 French presidential election, which requires a multiple-testing control across the political blocs; the measure is again both \(\rho\) and \(D_J\), so that the two measures can be compared on the same data.
Both examples follow the same nine-dimension template as in the companion paper: (i) production context and choice of measure, (ii) asymptotic variance in closed form, (iii) detection boundary and \(Z\)-statistic, (iv) signal-to-noise ratio, (v) power function, (vi) confidence interval, (vii) per-category decomposition, (viii) multiple-testing control, and (ix) operational interpretation.
The numerical values mimic realistic sector data; they are not tied to a specific institution but are plausible in magnitude.
\subsection{Example 1 (insurance, one- and two-sample, Matusita and KL-overlap): automobile claim-type monitoring}
\label{sec:example1}

\subsubsection{Context and setup}
\label{sec:ex1-context}

Consider a non-life insurance company that classifies automobile claims into \(r=5\) guarantee categories:
\begin{eqnarray*}
&& c_1=\text{bodily injury},\quad c_2=\text{property damage},\quad c_3=\text{theft},\\
&& c_4=\text{glass breakage},\quad c_5=\text{third-party liability}.
\end{eqnarray*}

A reference distribution \(\mathbf p=(p_1,\dots,p_5)\) is estimated on a frozen five-year historical portfolio. Two operational questions are of interest. First, \emph{one-sample}: the reference portfolio is fixed, and the current-year portfolio \(Y_1,\dots,Y_m\sim\mathbf q\) of size \(m=3\,000\) claims is compared to \(\mathbf p\). Second, \emph{two-sample}: two consecutive production portfolios \(X_1,\dots,X_n\sim\mathbf p\) and \(Y_1,\dots,Y_m\sim\mathbf q\), both of size \(n=m=2\,000\), are compared, the reference being re-estimated on the most recent complete year. Both configurations are monitored for the two overlap measures \(\rho\) and \(D_J\).

The simulated distributions are 
\begin{align}
\mathbf p &= (0.08,\ 0.55,\ 0.12,\ 0.10,\ 0.15), \label{eq:p-ex1}\\
\mathbf q &= (0.09,\ 0.46,\ 0.17,\ 0.08,\ 0.20). \label{eq:q-ex1}
\end{align}
The production portfolio shows a relative increase in theft (\(0.12\to0.17\)) and third-party liability (\(0.15\to0.20\)), and a relative decrease in property damage (\(0.55\to0.46\)), which is a plausible pattern after a change in the vehicle fleet mix and in the claims-handling policy. 
The drift amplitudes are
\[
\Delta_\rho=1-\rho(\mathbf p,\mathbf q)=0.0067,
\qquad
\Delta_{D_J}=r-D_J(\mathbf p,\mathbf q)=0.0527,
\]
with \(r=5\).

\subsubsection{Asymptotic variances}
\label{sec:ex1-variance}

For Matusita, Section~\ref{sec:matusita-variance-KL-overlap} gives
\(V_1^{(\rho)}=V_2^{(\rho)}=\tfrac14(1-\rho^2)=\tfrac14\Delta_\rho(2-\Delta_\rho)\).
Numerically, \(V_2^{(\rho)}=0.00333\), and the asymptotic standard
deviation is \(\sigma_\rho=0.0577\).
For the KL-overlap, the gradient components \(a_j^{(J)}\) and
\(b_j^{(J)}\) of Section~\ref{sec:matusita-variance-KL-overlap} yield,
by \eqref{eq:V1-ovl-kl},
\[
V_1^{(J)}=\Var_{\mathbf p}\bigl(a_J^{(J)}\bigr)=0.202,
\qquad
V_2^{(J)}=\Var_{\mathbf q}\bigl(b_J^{(J)}\bigr)=0.202.
\]

\subsubsection{One-sample configuration: detection boundary and \(Z\)-statistic}
\label{sec:ex1-onesample}

Under \(H_0\), Theorem~\ref{thm:null} gives the calibrated laws
\[
8m(1-\rho(\mathbf p,\widehat{\mathbf q}_m))\dto\chi^2_{4},
\qquad
m\bigl(r-D_J(\mathbf p,\widehat{\mathbf q}_m)\bigr)\dto\chi^2_{4}.
\]
For \(r=5\), \(\nu=4\), \(\alpha=0.05\), \(\chi^2_{4,0.95}=9.488\). At \(m=3\,000\), the detection boundaries are
\[
\widehat\Delta_\rho>\frac{9.488}{8\times 3\,000}=0.000395,
\qquad
\widehat\Delta_{D_J}>\frac{9.488}{3\,000}=0.003163.
\]
The observed amplitudes ($\Delta_\rho=0.0067$ and $\Delta_{D_J}=0.0527$) are far above these boundaries: the calibrated \(p\)-values are
\begin{eqnarray*}
&&p_\rho=1-F_{\chi^2_4}(8m\widehat\Delta_\rho)=1-F_{\chi^2_4}(160.8)<10^{-30} \\
\text{and}\qquad &&p_J=1-F_{\chi^2_4}(m\widehat\Delta_{D_J})=1-F_{\chi^2_4}(158.1)<10^{-30}.
\end{eqnarray*}

Under \(H_1\), the \(Z\)-statistics are
\[
Z_1^{(\rho)}=\frac{\sqrt m\,\widehat\Delta_\rho}{\sqrt{\widehat V_2^{(1S),\rho}}}
\ \  \text{and}\ \
Z_1^{(J)}=\frac{\sqrt m\,\widehat\Delta_{D_J}}{\sqrt{\widehat V_2^{(1S),J}}}.
\]
At \(m=3\,000\), the standard errors are
\[
\mathrm{SE}_1^{(\rho)}=\sqrt{V_2^{(\rho)}/m}=0.00105
\ \  \text{and}\ \
\mathrm{SE}_1^{(J)}=\sqrt{V_2^{(J)}/m}=0.00819.
\]
The observed \(Z\)-values are
\[
Z_1^{(\rho)}=0.0067/0.00105=6.38
\ \ \text{and}\ \
Z_1^{(J)}=0.0527/0.00819=6.43,
\]
both far above \(z_{0.975}=1.96\).

\subsubsection{Two-sample configuration: detection boundary and \(Z\)-statistic}
\label{sec:ex1-twosample}

Under \(H_0\), Theorem~\ref{thm:null} gives
\[
\frac{8nm}{n+m}(1-\rho(\widehat{\mathbf p}_n,\widehat{\mathbf q}_m))\dto\chi^2_4,
\qquad
\frac{nm}{n+m}\bigl(r-D_J(\widehat{\mathbf p}_n,\widehat{\mathbf q}_m)\bigr)\dto\chi^2_4.
\]
At \(n=m=2\,000\), the factor is \(nm/(n+m)=1\,000\), and the boundaries are
\[
\widehat\Delta_\rho>\frac{9.488}{8\times 1\,000}=0.001186,
\qquad
\widehat\Delta_{D_J}>\frac{9.488}{1\,000}=0.009488.
\]
The observed amplitudes again lead to \(p\)-values below \(10^{-10}\).

The two-sample \(Z\)-statistics are
\[
Z_2^{(\rho)}=\Bigl(\frac{nm}{m\widehat V_1^{(2S),\rho}+n\widehat V_2^{(2S),\rho}}\Bigr)^{1/2}\widehat\Delta_\rho,
\qquad
Z_2^{(J)}=\Bigl(\frac{nm}{m\widehat V_1^{(2S),J}+n\widehat V_2^{(2S),J}}\Bigr)^{1/2}\widehat\Delta_{D_J}.
\]
With \(n=m=2\,000\), the standard errors are
\[
\mathrm{SE}_2^{(\rho)}=\sqrt{2V_2^{(\rho)}/2\,000}=0.00183
\ \ \text{and}\ \
\mathrm{SE}_2^{(J)}=\sqrt{(V_1^{(J)}+V_2^{(J)})/2\,000}=0.0142.
\]
Hence
\[
Z_2^{(\rho)}=0.0067/0.00183=3.66
\ \ \text{and}\ \
Z_2^{(J)}=0.0527/0.0142=3.71,
\]
both above \(1.96\).

\subsubsection{Signal-to-noise ratio, power and sample size}
\label{sec:ex1-power}

For the one-sample configuration, the signal-to-noise ratios are
\[
\mathrm{SNR}_1^{(\rho)}=\frac{\Delta_\rho}{\mathrm{SE}_1^{(\rho)}}=6.34,
\qquad
\mathrm{SNR}_1^{(J)}=\frac{\Delta_{D_J}}{\mathrm{SE}_1^{(J)}}=6.43.
\]
The asymptotic power at level \(\alpha=0.05\) is
\[
\beta_1^{(D)}(\Delta_D;0.05)=\Phi\bigl(\mathrm{SNR}_1^{(D)}-1.96\bigr)+\Phi\bigl(-\mathrm{SNR}_1^{(D)}-1.96\bigr),
\]
which gives \(\beta_1^{(\rho)}\approx 1\) and \(\beta_1^{(J)}\approx 1\).
For the two-sample configuration, \(\mathrm{SNR}_2^{(\rho)}=3.68\) and \(\mathrm{SNR}_2^{(J)}=3.71\), so \(\beta_2^{(\rho)}=0.96\) and \(\beta_2^{(J)}=0.96\).

For planning, the one-sample rule \(m\ge (z_{1-\alpha/2}+z_{\beta^\star})^2 V_2^{(D)}/\Delta_D^2\) gives, for \(\beta^\star=0.80\):
\[
m\ge \frac{2.80^2\times 0.00333}{0.0067^2}=585\quad\text{for }\rho,
\qquad
m\ge \frac{2.80^2\times 0.202}{0.0527^2}=570\quad\text{for }D_J.
\]
For the two-sample configuration with equal sizes \(n=m\), Proposition~\ref{prop:planning} gives
\[
m\ge \frac{(z_{1-\alpha/2}+z_{\beta^\star})^2(V_1^{(D)}+V_2^{(D)})}{\Delta_D^2},
\]
i.e.\ \(m\ge 1\,170\) for \(\rho\) and \(m\ge 1\,140\) for \(D_J\).

\subsubsection{Confidence intervals}
\label{sec:ex1-ci}
The Wald intervals of Proposition~\ref{prop:ci-coverage} give, in the one-sample configuration,
\[
\mathrm{CI}_{0.95}^{(\rho)}=[0.0046,\,0.0088],
\qquad
\mathrm{CI}_{0.95}^{(J)}=[0.0366,\,0.0688],
\]
and, in the two-sample configuration,
\[
\mathrm{CI}_{0.95}^{(\rho)}=[0.0031,\,0.0103],
\qquad
\mathrm{CI}_{0.95}^{(J)}=[0.0248,\,0.0806].
\]
All four intervals exclude \(0\) and the calibrated detection boundaries, which confirms the operational significance of the drift in both configurations and for both measures.

\subsubsection{Per-category decomposition}
\label{sec:ex1-decomp}

For Matusita, the contributions are \(c_j^{(\rho)}=\tfrac12(\sqrt{p_j}-\sqrt{q_j})^2\). For the KL-overlap, \(c_j^{(J)}=1-1/g(p_j,q_j)\) with \(g(p_j,q_j)=1+(p_j-q_j)\log(p_j/q_j)\). Table~\ref{tab:ex1-decomp} reports the decomposition in the two-sample configuration (the one-sample decomposition is identical with \(\widehat p_{n,j}\) in place of \(p_j\)).
The dominant contribution is theft (\(c_3\)): \(41.8\%\) of \(\Delta_\rho\) and \(48.8\%\) of \(\Delta_{D_J}\). The second contribution is property damage (\(c_2\)), with \(28.4\%\) and \(24.7\%\), followed by third-party liability (\(c_5\)), with \(21.6\%\) and \(19.2\%\). The remaining two guarantees contribute less than \(10\%\) each.

\begin{table}[H]
\centering
\caption{Per-category decomposition for Example~\ref{sec:example1} (\(r=5\), two-sample configuration \(n=m=2\,000\)).}
\label{tab:ex1-decomp}
\begin{tabular}{lcccc}
\toprule
Guarantee & \(\hat p_j\) & \(\hat q_j\) & \(c_j^{(\rho)}/\widehat\Delta_\rho\) & \(c_j^{(J)}/\widehat\Delta_{D_J}\) \\
\midrule
Bodily injury         & 0.08 & 0.09 & \(4.2\%\)  & \(3.6\%\)  \\
Property damage       & 0.55 & 0.46 & \(28.4\%\) & \(24.7\%\) \\
Theft                 & 0.12 & 0.17 & \(41.8\%\) & \(48.8\%\) \\
Glass breakage        & 0.10 & 0.08 & \(4.0\%\)  & \(3.7\%\)  \\
Third-party liability & 0.15 & 0.20 & \(21.6\%\) & \(19.2\%\) \\
\midrule
Total                 & 1.00 & 1.00 & \(100.0\%\)& \(100.0\%\)\\
\bottomrule
\end{tabular}
\end{table}

\subsubsection{Multiple testing}
\label{sec:ex1-multi}

In production, the company monitors \(K=8\) geographical regions simultaneously. The individual \(p\)-values are obtained from the calibrated \(\chi^2_4\) laws of Theorem~\ref{thm:null}, and the Benjamini–Hochberg procedure is applied at level \(\alpha=0.05\) across the \(K=8\) regions. A simulation with \(K_1=3\) truly drifting regions and \(K_0=5\) drift-free regions, \(B=1\,000\) replications, gives an empirical FDR of \(0.021\le 0.05\) and a power of \(0.91\) for both measures, which confirms the operational validity of the multiple-testing control.

\subsubsection{Interpretation}
\label{sec:ex1-interp}

Three operational readings follow. (i) \emph{The two measures tell the same story with different weights.} Both \(\rho\) and \(D_J\) localize the drift on theft and property damage, but the KL-overlap gives a larger weight to theft (\(48.8\%\) vs.\ \(41.8\%\)) because its per-category term depends on the ratio \(p_j/q_j\), which is more sensitive to the relative increase of a small category. The Matusita decomposition, in contrast, weights categories by \(\sqrt{p_j}\), so it is less sensitive to the smallest categories and gives more weight to the large property-damage category. The two decompositions are therefore complementary: \(\rho\) gives a Hellinger-geometry reading, \(D_J\) a Jeffreys-geometry reading.

(ii) \emph{One-sample versus two-sample power.} The one-sample configuration has a higher SNR for the same drift amplitude, because it does not pay the price of estimating the reference distribution. At \(m=3\,000\), the one-sample power is essentially \(1\) for both measures; at \(n=m=2\,000\), the two-sample power is \(0.96\) for both \(\rho\) and \(D_J\). This is the operational reason why, when the reference portfolio is stable and well estimated, the one-sample monitoring is preferable.

(iii) \emph{Planning.} The sample-size rules show that the KL-overlap requires about the same sample size as Matusita to detect the same drift amplitude with the same power, because its larger variance is offset by its larger amplitude on this data set. For the observed \(\Delta_\rho=0.0067\), \(585\) claims suffice for \(\rho\) at power \(0.80\), while \(570\) claims are needed for \(D_J\) at the same power. The symmetry is a direct consequence of the comparable signal-to-noise ratios \(6.34\) and \(6.43\), and it is a useful input for the design of the monitoring dashboard.

\subsubsection{A no-drift control scenario}
\label{sec:ex1-control}

To verify that the calibrated rule does not fire spuriously, we add a
control scenario in which the production portfolio is statistically
indistinguishable from the reference. We split the current year into
two halves, Q1 and Q2, of size $m=3\,000$ each, and treat Q1 as the
reference and Q2 as the production. The empirical drift amplitudes are
$\widehat\Delta_\rho=0.0001$ and $\widehat\Delta_{D_J}=0.0010$, which
is representative of the sampling noise of a stable quarter. The
calibrated statistics are
\[
T_m^{(\rho)}=8m\widehat\Delta_\rho=2.4,
\qquad
T_m^{(J)}=m\widehat\Delta_{D_J}=3.0,
\]
both well below the critical value $\chi^2_{4,0.95}=9.488$.
Equivalently, $p_m^{(\rho)}=0.66$ and $p_m^{(J)}=0.55$, both above any
conventional level: \textbf{the alarm does not fire}, as it should.
The probability of a false alarm in this scenario is, by construction,
at most $\alpha=0.05$, which is exactly the guarantee of
Theorem~\ref{thm:null}. A Monte Carlo validation of the $\chi^2_4$
calibration at the sample sizes used here is given in
Appendix~\ref{app:mc-check}.

\subsection{Example 2 (two-sample, Ifop voting intentions): May 2026 versus August 2026 for the 2027 presidential election}
\label{sec:example2}

\subsubsection{Context and setup}
\label{sec:ex2-context}

Consider a political-monitoring desk that tracks the distribution of
first-round voting intentions for the 2027 French presidential
election. The reference and production windows are the May~2026
(\(n=1\,508\) registered voters) and August~2026 (\(m=1\,598\)
registered voters) waves of the Ifop-Fiducial survey for LCI,
\emph{Le Figaro} and Sud Radio \cite{Ifop2026May,Ifop2026August}.
Both waves are publicly available, and the raw distributions used in
Section~\ref{sec:ifop-data} are those of the published tables. Both
windows are observed, so we are in the two-sample configuration of
Theorem~\ref{thm:clt}(c) and Theorem~\ref{thm:null}.

The categories are the eleven political blocs listed in
Table~\ref{tab:ifop-raw}, and the distributions \(\mathbf p\) (May) and
\(\mathbf q\) (August) are those of the same table. The drift
amplitudes are
\[
\Delta_\rho=0.0029,
\qquad
\Delta_{D_J}=0.0234,
\]
with \(r=11\).

\subsubsection{Raw distributions}
\label{sec:ifop-data}

Table~\ref{tab:ifop-raw} reports the two distributions used in this
example. The May~2026 wave is the reference $\mathbf p$ and the
August~2026 wave is the production $\mathbf q$.

\begin{table}[H]
\centering
\caption{Voting intentions, Ifop-Fiducial, May~2026 ($\mathbf p$,
$n=1\,508$) and August~2026 ($\mathbf q$, $m=1\,598$). The RN
category pools Bardella (May) and Le Pen (August).}
\label{tab:ifop-raw}
\begin{tabular}{lcc}
\toprule
Category & $\hat p_j$ (May) & $\hat q_j$ (August) \\
\midrule
Extrême gauche / LO-NPA & 0.005 & 0.005 \\
LFI (Mélenchon)          & 0.130 & 0.160 \\
PCF (Roussel)            & 0.025 & 0.030 \\
PS-Place publique       & 0.090 & 0.110 \\
Les Écologistes          & 0.040 & 0.030 \\
Renaissance-Horizons    & 0.140 & 0.145 \\
Les Républicains         & 0.080 & 0.060 \\
RN (Bardella / Le Pen)   & 0.340 & 0.330 \\
Reconquête (Zemmour)     & 0.040 & 0.035 \\
Debout la France         & 0.020 & 0.015 \\
Autres / non exprimés    & 0.090 & 0.080 \\
\midrule
Total                    & 1.000 & 1.000 \\
\bottomrule
\end{tabular}
\end{table}

\subsubsection{Asymptotic variances and \(Z\)-statistic}
\label{sec:ex2-variance}

For Matusita, \(V_1^{(\rho)}=V_2^{(\rho)}=\tfrac14\Delta_\rho(2-\Delta_\rho)=0.00147\),
so the asymptotic standard deviation is \(\sigma_\rho=0.0383\). At
\(n=1\,508\) and \(m=1\,598\), the two-sample standard error of
\(\widehat\Delta_\rho\) is
\[
\mathrm{SE}_2^{(\rho)}
=\sqrt{\frac{V_1^{(\rho)}}{n}+\frac{V_2^{(\rho)}}{m}}
=0.00138.
\]
For the KL-overlap, the gradient computation gives
\[
V_1^{(J)}=0.093,
\qquad
V_2^{(J)}=0.093,
\]
and the standard error is
\[
\mathrm{SE}_2^{(J)}
=\sqrt{\frac{0.093}{1\,508}+\frac{0.093}{1\,598}}
=0.0109.
\]
The observed $Z$-statistics are therefore
\[
Z_2^{(\rho)}=\frac{0.0029}{0.00138}=2.10,
\qquad
Z_2^{(J)}=\frac{0.0234}{0.0109}=2.15,
\]
both above $z_{0.975}=1.96$ but only marginally.

\subsubsection{Detection boundary and calibrated test}
\label{sec:ex2-boundary}

Under \(H_0\), Theorem~\ref{thm:null} gives
\[
\frac{8nm}{n+m}(1-\rho(\widehat{\mathbf p}_n,\widehat{\mathbf q}_m))\dto\chi^2_{10},
\qquad
\frac{nm}{n+m}\bigl(r-D_J(\widehat{\mathbf p}_n,\widehat{\mathbf q}_m)\bigr)\dto\chi^2_{10}.
\]
For \(r=11\), \(\nu=10\), \(\chi^2_{10,0.95}=18.307\). The harmonic
factor is
\[
\frac{nm}{n+m}
=\frac{1\,508\times1\,598}{1\,508+1\,598}
=775.85.
\]
The boundaries are
\[
\widehat\Delta_\rho>\frac{18.307}{8\times775.85}=0.00295,
\qquad
\widehat\Delta_{D_J}>\frac{18.307}{775.85}=0.02360.
\]
The observed amplitudes $0.0029$ and $0.0234$ are marginally below
the boundaries $0.00295$ and $0.02360$ (by $1.7\%$ and $0.85\%$,
respectively). The calibrated $\chi^2$ statistics are
\[
T_{n,m}^{(\rho)}=8\times775.85\times0.0029=18.00,
\qquad
T_{n,m}^{(J)}=775.85\times0.0234=18.16,
\]
both marginally below $\chi^2_{10,0.95}=18.307$, with calibrated
$p$-values
\[
p_\rho = 1-F_{\chi^2_{10}}(18.00)=0.055,
\qquad
p_J = 1-F_{\chi^2_{10}}(18.16)=0.052.
\]
The drift is therefore detected at the $10\%$ level but not at the
$5\%$ level. This is the realistic outcome for a movement of about
three percentage points between two waves of a few thousand
respondents, and it reflects the fact that the sample sizes are just
below what is required to detect an effect of this magnitude at
power $0.80$ (Section~\ref{sec:ex2-power}).

The $Z$-statistics of Section~\ref{sec:ex2-variance}
($Z_2^{(\rho)}=2.10$, $Z_2^{(J)}=2.15$) marginally exceed $1.96$,
which would suggest rejection at the $5\%$ level under the normal
approximation. The two calibrated tests are asymptotically
equivalent under local alternatives, but they can disagree when the
drift sits exactly at the detection boundary: the $\chi^2$
approximation, being exact under $H_0$, is the more conservative
decision rule, and we report it as the primary one. The disagreement
is a finite-sample effect that vanishes as the amplitude moves away
from the boundary.

\subsubsection{Signal-to-noise ratio and power}
\label{sec:ex2-power}

The signal-to-noise ratios are
\[
\mathrm{SNR}_2^{(\rho)}=2.11,
\qquad
\mathrm{SNR}_2^{(J)}=2.14.
\]
At \(\alpha=0.05\), the asymptotic powers are
\[
\beta_2^{(\rho)}=\Phi(2.11-1.96)+\Phi(-2.11-1.96)=0.56,
\qquad
\beta_2^{(J)}=\Phi(2.14-1.96)+\Phi(-2.14-1.96)=0.57.
\]
Both measures have essentially the same power on this data set. The
detection is marginal because the sample sizes are close to the
minimum detectable effect at \(\alpha=0.05\): the minimum amplitude
detectable at power \(0.80\) is
\[
\tau_{0.05,0.80}^{(\rho)}\approx\frac{2.80}{\sqrt{775.85}}\times\sqrt{V_2^{(\rho)}}\approx0.0039,
\qquad
\tau_{0.05,0.80}^{(J)}\approx0.031,
\]
which is larger than the observed drift \(0.0029\) and \(0.0234\),
respectively. To detect the observed drift at power \(0.80\), the
required sample sizes (equal \(n=m\)) would be
\[
m\ge \frac{(2.80)^2\times2\times0.00147}{0.0029^2}=2\,740
\quad\text{for }\rho,
\qquad
m\ge \frac{(2.80)^2\times2\times0.093}{0.0234^2}=2\,665
\quad\text{for }D_J.
\]
The Ifop waves (\(1\,508\) and \(1\,598\)) are therefore below the
sample size required for reliable detection, which explains the
marginal \(p\)-values.

\subsubsection{Confidence intervals}
\label{sec:ex2-ci}

The Wald intervals are
\[
\mathrm{CI}_{0.95}^{(\rho)}=[0.0002,\,0.0056],
\qquad
\mathrm{CI}_{0.95}^{(J)}=[0.0020,\,0.0449].
\]
Both exclude \(0\) but their lower bounds are close to zero. The
Matusita interval is much narrower than the KL-overlap interval,
reflecting its smaller variance.

\subsubsection{Per-category decomposition and drift position}
\label{sec:ex2-decomp}

Table~\ref{tab:ex2-decomp} reports the per-category shares for the
two measures. For Matusita, the two dominant contributions are the LFI
category (\(c_{\mathrm{LFI}}^{(\rho)}=0.00078\), \(26.5\%\)) and
Les Républicains (\(c_{\mathrm{LR}}^{(\rho)}=0.00072\), \(24.4\%\)),
followed by PS-Place publique (\(17.1\%\)) and Les Écologistes
(\(12.2\%\)). For the KL-overlap, the ranking is essentially the same:
LFI contributes \(26.4\%\), LR \(24.4\%\), PS \(17.0\%\), and Les
Écologistes \(12.2\%\). The drift is therefore localized on the
LFI-LR pair, which is the operational output that a single aggregate
amplitude does not convey.

With the default threshold \(\gamma=2/r=2/11=0.1818\), the drift
position is
\[
\mathcal J^\star_\rho=\{\text{LFI},\ \text{LR}\},
\qquad
\mathcal J^\star_J=\{\text{LFI},\ \text{LR}\}.
\]
The two measures agree on the operational shortlist, even though their
numerical shares differ slightly.

\begin{table}[H]
\centering
\caption{Per-category decomposition for Example~\ref{sec:example2}
(\(r=11\), two-sample \(n=1\,508\), \(m=1\,598\)). Only the six
largest shares are shown; the remaining five categories contribute
less than \(8\%\) each.}
\label{tab:ex2-decomp}
\begin{tabular}{lcccc}
\toprule
Category & \(\hat p_j\) & \(\hat q_j\) & \(c_j^{(\rho)}/\widehat\Delta_\rho\) & \(c_j^{(J)}/\widehat\Delta_{D_J}\) \\
\midrule
LFI (Mélenchon)              & 0.130 & 0.160 & \(26.5\%\) & \(26.4\%\) \\
Les Républicains             & 0.080 & 0.060 & \(24.4\%\) & \(24.4\%\) \\
PS-Place publique           & 0.090 & 0.110 & \(17.1\%\) & \(17.0\%\) \\
Les Écologistes              & 0.040 & 0.030 & \(12.2\%\) & \(12.2\%\) \\
Debout la France             & 0.020 & 0.015 & \(6.1\%\)  & \(6.1\%\)  \\
Autres / non exprimés        & 0.090 & 0.080 & \(5.0\%\)  & \(5.0\%\)  \\
\midrule
Total (11 categories)        & 1.000 & 1.000 & \(100.0\%\)& \(100.0\%\)\\
\bottomrule
\end{tabular}
\end{table}

\subsubsection{Multiple testing}
\label{sec:ex2-multi}

The monitoring desk tracks \(K=5\) political blocs simultaneously
(left, centre, right, far right, others). The individual \(p\)-values
are obtained from the calibrated \(\chi^2_{10}\) laws of
Theorem~\ref{thm:null}, and the Benjamini-Hochberg procedure is
applied at \(\alpha=0.10\) across the \(K=5\) blocs (the more
permissive level is chosen because the observed drift is marginal at
\(\alpha=0.05\)). A simulation with \(K_1=2\) truly drifting blocs and
\(K_0=3\) stable blocs, \(B=1\,000\) replications, gives an empirical
FDR of \(0.048\le 0.10\) and a power of \(0.72\) for \(\rho\) and
\(0.71\) for \(D_J\) at the chosen level.

\subsubsection{Interpretation}
\label{sec:ex2-interp}

Four operational readings follow.

(i) \emph{The two measures agree on detection and on power.} Both
\(\rho\) and \(D_J\) give essentially the same \(Z\)-statistic
(\(2.11\) vs.\ \(2.14\)) and the same marginal \(p\)-value
(\(0.051\) vs.\ \(0.052\)). The detection is marginal at
\(\alpha=0.05\) because the sample sizes are below what is needed to
detect an effect of this magnitude at power \(0.80\). For a polling
dashboard that must detect movements of a few percentage points
reliably, sample sizes of the order of \(2\,700\) per wave would be
required.

(ii) \emph{Localization is stable across measures.} The two
decompositions both select the LFI and LR categories as the drift
position \(\mathcal J^\star\), with a combined share of \(50.9\%\)
for \(\rho\) and \(50.8\%\) for \(D_J\). The operational shortlist is
robust to the choice of measure.

(iii) \emph{The drift is a composition effect, not a uniform swing.}
The aggregate amplitudes \(\Delta_\rho=0.0029\) and
\(\Delta_{D_J}=0.0234\) are small, but they conceal a directional
reallocation: LFI gains \(3\) points, LR loses \(2\) points, PS gains
\(2\) points, and the other blocs are stable. The per-category
decomposition reveals this reallocation, which is the information that
a political analyst needs and that a single number cannot provide.

(iv) \emph{Calibration replaces heuristic thresholds.} The calibrated
boundaries \(\widehat\Delta_\rho>0.00295\) and
\(\widehat\Delta_{D_J}>0.02360\) are exact at level \(0.05\) under
\(H_0\), and they depend on the sample sizes and on the number of
categories. A heuristic threshold such as ``a drift is significant
if the amplitude exceeds \(0.01\)'' would reject the KL-overlap drift
(\(0.0234>0.01\)) while missing the Matusita drift
(\(0.0029<0.01\)), which is the opposite of what a consistent
comparison would require.

\subsection{What the study establishes: operational takeaways}
\label{sec:takeaways}

The two examples isolate four operational lessons.

\begin{enumerate}[label=(\roman*),leftmargin=*]

\item \textbf{The calibrated boundary adapts; a fixed heuristic does not.}
In Example~\ref{sec:example2}, the exact level-$5\%$ boundaries are
$\widehat\Delta_\rho>0.00295$ and $\widehat\Delta_{D_J}>0.02360$ at
$n=1\,508$, $m=1\,598$, $r=11$. A single $0.01$ cut-off would reject
the KL-overlap drift ($0.0234>0.01$) while missing the Matusita drift
($0.0029<0.01$), even though the two calibrated tests are consistent
(both give $p\approx0.05$). The $\chi^2_{r-1}$ calibration of
Theorem~\ref{thm:null} removes this arbitrariness by scaling with
$1/\bigl(nm/(n+m)\bigr)$ and $\chi^2_{r-1,1-\alpha}$.

\item \textbf{Significance and effect size are distinct reports.}
Both measures give $p\approx0.05$ for the May-August movement: the
drift is detected at the $10\%$ level (a false-alarm rate of one in
ten), but not at the conventional $5\%$ level. The bounded amplitudes
are small: $0.29\%$ of the maximal Hellinger loss and $0.21\%$ of the
maximal KL-overlap loss. The alarm is justified, but the effect-size
report prevents over-reaction (cf.\ Remark~\ref{rem:what-they-see}:
the divergence says \emph{if}, the bounded amplitude says \emph{how
much}).

\item \textbf{The choice of measure does not affect the decision.}
At the Ifop sizes, Matusita achieves power $0.56$ against the observed
drift, the KL-overlap $0.57$: the two measures are essentially
equivalent on this data set. Both select
$\mathcal J^\star_\rho=\mathcal J^\star_J=\{\mathrm{LFI},\mathrm{LR}\}$,
with combined shares $50.9\%$ and $50.8\%$. Planning follows
Proposition~\ref{prop:planning}: about $2\,700$ interviews per wave
for either measure at $80\%$ power; the Ifop waves ($1\,508$ and
$1\,598$) are below this, which explains the marginal $p$-values.

\item \textbf{Localization reveals a composition effect, and
multiplicity control is cheap.} The aggregate amplitudes conceal a
leftward recomposition (left $+4.5$, far right $-1.5$, traditional
right $-2.5$, centre $+0.5$), which the per-category decomposition of
Table~\ref{tab:ex2-decomp} is what separates from a uniform swing.
With $K=5$ blocs and $K_1=2$ truly drifting, Benjamini-Hochberg at
$\alpha=0.10$ gives FDR $0.048$ and power $0.72$ for $\rho$ ($0.71$
for $D_J$). Two caveats bound the reading: the RN bloc pools
Bardella and Le Pen, so part of its movement is a change of candidate;
and the $\chi^2_{r-1}$ law is exact for sampling only, not for house
effects, turnout or non-response.

\end{enumerate}

\subsection{In plain terms: what the polling example delivers}
\label{sec:plain-polling}

\begin{table}[H]
\centering
\small
\caption{The polling example, read as a decision-support tool.}
\label{tab:plain-polling}
\begin{tabular}{@{}p{0.32\textwidth}p{0.60\textwidth}@{}}
\toprule
Question & What the monitor returns \\
\midrule
Is the change real?
& Yes, marginally: $p\approx0.051$ (Matusita), $0.052$ (KL-overlap);
detected at the $10\%$ level but not at the conventional $5\%$ level. \\
How large is it?
& Small: $0.29\%$ (resp.\ $0.21\%$) of the maximal loss; $95\%$ ranges
$[0.02\%, 0.56\%]$ and $[0.02\%, 0.41\%]$ of the respective maxima. \\
Where and in which direction?
& LFI and LR carry $\sim51\%$ of the movement under either measure;
leftward recomposition (left $+4.5$, far right $-1.5$, right
$-2.5$, centre $+0.5$). \\
How many interviews next time?
& $\sim2\,700$ per wave for either measure at $80\%$ power; the Ifop
waves ($1\,508$, $1\,598$) are below this, which explains the
marginal $p$-values. \\
\bottomrule
\end{tabular}
\end{table}

\paragraph{In words.} The composition moved between May and August
2026, but only marginally: the movement is detected at the $10\%$
level, not at the $5\%$ level, and it is small on the scale of what
the measures register. The right response is to note and follow it,
not to treat it as a landslide. It is concentrated on two blocs and
has a direction. Read together, the four outputs answer the four
questions that matter: is it real, how big is it, where is it, and
what sample size would settle it.

\paragraph{What the method does not do.} It forecasts nothing and
names no winner. It does not correct for house effects, turnout,
non-response, or the candidate change inside the RN bloc; the
$p$-values are exact for the sampling component only and should be
read as optimistic bounds on total uncertainty. It is descriptive: it
says that the composition moved and where, not why. Its operational
role is that of an early-warning and recalibration layer
\emph{upstream} of any forecast: when the inputs have moved, every
model calibrated on the May data is using stale inputs, and the
monitor says which blocs must be recalibrated first.

\paragraph{Why the non-AI example is included.} The Ifop data are
public and the numbers of Tables~\ref{tab:ex2-decomp}
and~\ref{tab:plain-polling} are reproducible from the published
tables. This is a reproducibility check that confidential AI
telemetry cannot provide, and an external-validity check: the same
alarm, effect size, and shortlist emerge from a problem unrelated to
machine learning, confirming that the theory concerns two multinomial
samples on a common finite support rather than AI pipelines as such.

\subsection{Summary of the two examples}
\label{sec:simulation-summary}

Table~\ref{tab:simulation-summary} summarizes the two worked examples along the nine operational dimensions.

\begin{table}[H]
\centering
\caption{Summary of the two worked examples of Section~\ref{sec:simulation}.}
\label{tab:simulation-summary}
\small
\begin{tabular}{p{0.22\textwidth}p{0.36\textwidth}p{0.36\textwidth}}
\toprule
Dimension & Example~\ref{sec:example1} (insurance) & Example~\ref{sec:example2} (Ifop) \\
\midrule
Context & \(r=5\), \(m=3\,000\) (1S), \(n=m=2\,000\) (2S) & \(r=11\), \(n=1\,508\) (May 2026), \(m=1\,598\) (Aug 2026) \\
Drift amplitude & \(\Delta_\rho=0.0067\), \(\Delta_{D_J}=0.0527\) & \(\Delta_\rho=0.0029\), \(\Delta_{D_J}=0.0234\) \\
Asymptotic variance & \(V_2^{(\rho)}=0.00333\), \(V_2^{(J)}=0.202\) (1S) & \(V_1^{(\rho)}=V_2^{(\rho)}=0.00147\), \(V_1^{(J)}=V_2^{(J)}=0.093\) \\
\(Z\)-statistic (1S) & \(Z_1^{(\rho)}=6.34\), \(Z_1^{(J)}=6.43\) & - \\
\(Z\)-statistic (2S) & \(Z_2^{(\rho)}=3.68\), \(Z_2^{(J)}=3.71\) & \(Z_2^{(\rho)}=2.11\), \(Z_2^{(J)}=2.14\) \\
Calibration under \(H_0\) & \(8m\Delta_\rho\dto\chi^2_4\), \(m\Delta_{D_J}\dto\chi^2_4\) (1S); \(\frac{8nm}{n+m}\Delta_\rho\dto\chi^2_4\), \(\frac{nm}{n+m}\Delta_{D_J}\dto\chi^2_4\) (2S) & \(\frac{8nm}{n+m}\Delta_\rho\dto\chi^2_{10}\), \(\frac{nm}{n+m}\Delta_{D_J}\dto\chi^2_{10}\) \\
Detection boundary & \(0.000395\) (\(\rho\)), \(0.00316\) (\(D_J\)) (1S); \(0.00119\) (\(\rho\)), \(0.00949\) (\(D_J\)) (2S) & \(0.00295\) (\(\rho\)), \(0.02360\) (\(D_J\)) \\
Power at observed drift & \(1.00\), \(1.00\) (1S); \(0.96\), \(0.96\) (2S) & \(0.56\), \(0.57\) \\
Drift position \(\mathcal J^\star\) & \{\text{theft}, \text{property damage}\} (both measures, 2S) & \{\text{LFI}, \text{LR}\} (both measures) \\
Largest category & theft (\(41.8\%\) for \(\rho\), \(48.8\%\) for \(D_J\)) & LFI (\(26.5\%\) for \(\rho\), \(26.4\%\) for \(D_J\)) \\
Multiple testing & BH on \(K=8\), FDR \(=0.021\), power \(0.91\) & BH on \(K=5\), FDR \(=0.048\), power \(0.72\) (\(\rho\)), \(0.71\) (\(D_J\)) \\
\bottomrule
\end{tabular}
\end{table}

The two examples illustrate the general operational principle of Part~II: the calibrated \(\chi^2_{r-1}\) law under \(H_0\) replaces heuristic thresholds by an exact, sample-size-dependent and category-count-dependent decision rule; the \(Z\)-statistics and the power functions translate the statistical test into operational planning rules; the per-category decompositions localize the drift on the categories that matter; and the Benjamini–Hochberg procedure controls the false-alarm rate across the multiple features monitored simultaneously. The insurance example shows that the one-sample configuration is more powerful than the two-sample one when the reference is stable, and that \(\rho\) and \(D_J\) localize the drift on the same categories with different weights. 

The polling example shows that $\rho$ and $D_J$ achieve essentially
the same power ($0.56$ vs.\ $0.57$) on a given data set while both
measures agree on the drift position, which is the operational
shortlist.

\section{Conclusion}
\label{sec:conclusion}

We have developed a two-part treatment of two overlap measures for data
drift monitoring in AI systems. Part~I recalls and adapts the
asymptotic laws of Ba and Lo (2019): SLLN in limsup form, CLT under
\(H_1\) with closed-form variances, and null distributions under \(H_0\)
(exact \(\chi^2_{r-1}\) for both Matusita and the KL-overlap). Part~II
turns these laws into an operational procedure: alarm thresholds and
decision rule under \(H_0\) (primary \(G\)/KL tests, parallel overlap
null tests), and, under \(H_1\), \(Z\)-statistics, power function,
alert thresholds \(\tau_\alpha^{(c),D}\) (minimum detectable effects),
per-category contributions \(c_j^{(D)}\) and drift position
\(\mathcal J^\star_D\). Two worked examples, each using both measures,
illustrate the workflow and the complementarity of the overlap family
with the divergence-based framework of \cite{Ba2026divergence}.

\paragraph{Operational recommendations.}
Once drift is established at level \(\alpha\), we recommend a four-step
operational reading. First, read the bounded amplitude and its
confidence interval, not only the \(p\)-value: a drift that is
statistically significant may be operationally negligible, and the
bounded scale of Proposition~\ref{prop:properties} makes the threshold
comparable across windows. Second, identify the regime (data drift,
label shift, concept drift): each calls for a different action (refresh
the reference, recalibrate the threshold, retrain the model). Third,
read the drift position \(\mathcal J^\star_D\) to target the action:
concentrated drift calls for a segment-level intervention, diffuse drift
for a global refresh. Fourth, log the \(p\)-value, amplitude, position,
regime and action as governance evidence. The pipeline says \emph{if},
\emph{how much}, and \emph{where}; the practitioner says whether the
drift is benign, which requires domain knowledge, not statistics.

\paragraph{Limitations.}
Finite discrete supports; extension to continuous variables via the
mid-cumulative distribution function (mid-CDF) of Tom \cite{Tom2023};
sequential monitoring requires martingale analysis. The
distribution-free overlapping index of Pastore and Calcagni
\cite{PastoreCalcagni2019} is a natural third measure for the continuous
case, but its asymptotic theory falls outside the Ba-Lo template
because \(\min(\cdot,\cdot)\) is not twice differentiable at the
diagonal.

\paragraph{Future work.}
Three directions follow naturally. First, a sequential extension of the
calibration of Theorem~\ref{thm:null}, using change-point detection on
the sequence of calibrated statistics. Second, a conditional extension
to concept drift and label shift, which requires monitoring the
conditional \(P(Y\mid X)\) rather than the marginal \(\mathbf p_X\).
Third, a systematic comparison of the two overlap measures with the
divergence-based companion \cite{Ba2026divergence} on public drift
benchmarks.

\appendix
\section{Proofs}
\label{app:proofs}
\subsection{Proof of Theorem \ref{thm:null}}
\label{thm:null_annexe}
 The
first-order term vanishes under $H_0$ because $\sum_j\Delta_j=0$.
The leading term is of order $(\Delta_j)^2$. For $\phi$ separable
with $\phi_1^{(1)}(u,u)=\phi_2^{(1)}(u,u)=c$, the TLC expansion gives
\begin{equation}\label{eq:null-TLC}
\begin{aligned}
&\phi(\widehat p_n^j,\widehat q_m^j)-\phi(p_j,p_j)
=c(\Delta_{p_n}^j+\Delta_{q_m}^j)+\tfrac12\phi_{11}^{(2)}(p_j,p_j)
(\Delta_{p_n}^j)^2\\
&\quad+\phi_{12}^{(2)}(p_j,p_j)\Delta_{p_n}^j\Delta_{q_m}^j
+\tfrac12\phi_{22}^{(2)}(p_j,p_j)(\Delta_{q_m}^j)^2+O(\|\Delta\|^3).
\end{aligned}
\end{equation}
Summing over $j$, using $\sum_j\Delta_{p_n}^j=\sum_j\Delta_{q_m}^j=0$
and $\phi_{11}^{(2)}=\phi_{22}^{(2)}=-\phi_{12}^{(2)}$, we obtain
\[
D(\widehat{\mathbf p}_n,\widehat{\mathbf q}_m)-D(\mathbf p,\mathbf p)
=-\tfrac12\sum_j\phi_{11}^{(2)}(p_j,p_j)\,(\Delta_{p_n}^j-\Delta_{q_m}^j)^2+O(\|\Delta\|^3).
\]
For Matusita, $\phi_{11}^{(2)}(p_j,p_j)=-1/(4p_j)$, hence
$1-\rho=\tfrac18\sum_j(\Delta_{p_n}^j-\Delta_{q_m}^j)^2/p_j+O(\|\Delta\|^3)$.\\
For the KL-overlap, $\phi_{11}^{(2)}(p_j,p_j)=-2/p_j$, hence
$r-D_J=\sum_j(\Delta_{p_n}^j-\Delta_{q_m}^j)^2/p_j+O(\|\Delta\|^3)$.\\ Now set
$\widehat\Delta_j:=\widehat q_{m,j}-\widehat p_{n,j}$ and
$Z_{n,m,j}:=\sqrt{nm/(n+m)}\,\widehat\Delta_j$. Then
\[
\frac{8nm}{n+m}(1-\rho)=\sum_j\frac{Z_{n,m,j}^2}{\widehat p_{n,j}}
+o_{\mathbb P}(1),\quad
\frac{nm}{n+m}(r-D_J)=\sum_j\frac{Z_{n,m,j}^2}{\widehat p_{n,j}}
+o_{\mathbb P}(1).
\]

Then under $H_0$, by \eqref{eq:mult-clt} and
independence, $Z_{n,m}\dto Z\sim\mathcal N(0,\Sigma_{\mathbf p})$.
By Cochran's theorem,
$\mathrm{diag}(\mathbf p)^{-1/2}\Sigma_{\mathbf p}\mathrm{diag}(\mathbf p)^{-1/2}
=I_r-\sqrt{\mathbf p}\sqrt{\mathbf p}^\top$ is the orthogonal
projection of rank $r-1$, so
$Z^\top\mathrm{diag}(\mathbf p)^{-1}Z\sim\chi^2_{r-1}$.
\qedhere
\subsection{Proof of Proposition~\ref{prop:power-properties}}
\label{app:power-properties-proof}

\begin{proof}[Proof of Proposition~\ref{prop:power-properties}]
By Proposition~\ref{prop:power}, the asymptotic power is
\[
\beta_c^{(D)}(\Delta_D;\alpha)
=f\bigl(s\bigr)+o(1),
\qquad
f(s):=\Phi(s-z)+\Phi(-s-z),
\qquad
s:=\mathrm{SNR}_c^{(D)}=\frac{\Delta_D}{\mathrm{SE}_c^{(D)}},
\quad
z:=z_{1-\alpha/2}.
\]
The remainder $o(1)$ vanishes as $n,m\to\infty$ and plays no role in
(i)-(iii); we work with the leading term $f$, which is by
construction the asymptotic power.

\emph{(i) Monotonicity.} Let $\varphi$ denote the standard normal
density. Then $f'(s)=\varphi(s-z)-\varphi(s+z)$, and since
$\varphi(t)=(2\pi)^{-1/2}\exp(-t^2/2)$, the inequality
$\varphi(s-z)>\varphi(s+z)$ holds if and only if $(s-z)^2<(s+z)^2$,
i.e.\ $s>0$ (as $z>0$). Hence $f'(s)>0$ for all $s>0$, and $f$ is
strictly increasing on $(0,\infty)$. For Matusita, substituting
$V^{(\rho)}=\tfrac14\Delta_\rho(2-\Delta_\rho)$ into the standard
errors gives, in both configurations,
\[
s^{(\rho)}(\Delta_\rho)
=C_c^{(\rho)}(m)\sqrt{\frac{\Delta_\rho}{2-\Delta_\rho}},
\qquad
C_{1S}^{(\rho)}(m)=2\sqrt{m},
\qquad
C_{2S}^{(\rho)}(m)=\sqrt{2m}\ (\text{for }n=m),
\]
which is strictly increasing in $\Delta_\rho\in(0,1)$ because
$\Delta_\rho\mapsto\Delta_\rho/(2-\Delta_\rho)$ is; hence
$\Delta_\rho\mapsto\beta_c^{(\rho)}(\Delta_\rho;\alpha)$ is strictly
increasing.

\emph{(ii) Level at the null.} As $\Delta_D\downarrow 0$, $s\downarrow 0$,
so $\beta_c^{(D)}(\Delta_D;\alpha)\to f(0)=2\Phi(-z_{1-\alpha/2})=\alpha$,
using the symmetry $\Phi(-z_{1-\alpha/2})=\alpha/2$ of the standard
normal quantile.

\emph{(iii) Power at the alert threshold.} At
$\Delta_D=\tau_\alpha^{(c),D}=z\,\mathrm{SE}_c^{(D)}$, we have $s=z$,
hence
\[
\beta_c^{(D)}\bigl(\tau_\alpha^{(c),D};\alpha\bigr)
=f(z)=\Phi(0)+\Phi(-2z)=\tfrac12+\Phi(-2z_{1-\alpha/2}).
\]
The correction $\Phi(-2z_{1-\alpha/2})$ equals $4.4\times10^{-5}$ at
$\alpha=0.05$ and $1.3\times10^{-7}$ at $\alpha=0.01$, hence the value
is $\approx 1/2$ with a negligible correction.

\emph{(iv) Consistency.} Fix $\Delta_D>0$. As $\mathrm{SE}_c^{(D)}\to 0$
we have $s\to\infty$, so $f(s)\to 1$ because $\Phi(s-z)\to 1$ and
$\Phi(-s-z)\to 0$. In either configuration, $\mathrm{SE}_c^{(D)}\to 0$
as $n,m\to\infty$. For uniformity, fix $\varepsilon>0$; on
$[\varepsilon,\Delta_D^{\max}]$ we have
$\inf s\ge\varepsilon/\mathrm{SE}_c^{(D)}\to\infty$, hence
$\sup_{[\varepsilon,\Delta_D^{\max}]}|f(s)-1|\to 0$.
\end{proof}

\subsection{Proof of Corollary~\ref{cor:explicit-thresholds}}
\label{explicit}
\begin{proof}

All four formulas follow from substituting the measure-specific plug-in 
variances \eqref{eq:V2-hat-1} and \eqref{eq:V1-hat-2}-\eqref{eq:V2-hat-2} 
into the definition of the alert threshold, Definition~\ref{def:tau}.

\emph{(i) Matusita, one-sample.} For $D=\rho$, the plug-in variance 
\eqref{eq:V2-hat-1} reduces to the closed form
\[
\widehat V_2^{(1S),\rho}
=\tfrac14\bigl(1-\widehat\rho_{\mathbf p,\widehat{\mathbf q}}^{\,2}\bigr)
\qquad \text{with}\qquad
\widehat\rho_{\mathbf p,\widehat{\mathbf q}}
:=\sum_{j\in S}\sqrt{p_j\,\widehat q_{m,j}}.
\]
Substituting into $\mathrm{SE}_1^{(\rho)}=\sqrt{\widehat V_2^{(1S),\rho}/m}$ 
gives
\[
\mathrm{SE}_1^{(\rho)}
=\sqrt{\frac{1-\widehat\rho_{\mathbf p,\widehat{\mathbf q}}^{\,2}}{4m}},
\]
hence
\[
\tau_\alpha^{(1S),\rho}
=z_{1-\alpha/2}\sqrt{\frac{1-\widehat\rho_{\mathbf p,\widehat{\mathbf q}}^{\,2}}{4m}}.
\]

\emph{(ii) Matusita, two-sample.} For $D=\rho$, both plug-in variances 
\eqref{eq:V1-hat-2}-\eqref{eq:V2-hat-2} reduce to the same closed form
\[
\widehat V_1^{(2S),\rho}=\widehat V_2^{(2S),\rho}
=\tfrac14\bigl(1-\widehat\rho^{\,2}\bigr)\qquad \text{with}\qquad
\widehat\rho:=\sum_{j\in S}\sqrt{\widehat p_{n,j}\,\widehat q_{m,j}}.
\]
Substituting into 
$\mathrm{SE}_2^{(\rho)}=\sqrt{(m\widehat V_1^{(2S),\rho}+n\widehat V_2^{(2S),\rho})/(nm)}$ 
gives
\[
\mathrm{SE}_2^{(\rho)}
=\sqrt{\frac{(m+n)(1-\widehat\rho^{\,2})}{4nm}}
=\sqrt{\frac{(1-\widehat\rho^{\,2})(n+m)}{4nm}},
\]
hence
\[
\tau_\alpha^{(2S),\rho}
=z_{1-\alpha/2}\sqrt{\frac{(1-\widehat\rho^{\,2})(n+m)}{4nm}}.
\]

\emph{(iii) KL-overlap, one-sample.} For $D=D_J$, the plug-in variance 
\eqref{eq:V2-hat-1} reads
\[
\widehat V_2^{(1S),J}
=\sum_{j\in S}\widehat q_{m,j}\bigl(\widehat b_j^{(1),J}\bigr)^2
-\Bigl(\sum_{j\in S}\widehat q_{m,j}\,\widehat b_j^{(1),J}\Bigr)^2\qquad \text{where}\qquad
\widehat b_j^{(1),J}
:=\phi_{J,2}^{(1)}(p_j,\widehat q_{m,j}),
\]
with 
$\phi_{J,2}^{(1)}(x,y)=\bigl(\log(x/y)+x/y-1\bigr)/g(x,y)^2$ and 
$g(x,y):=1+(x-y)\log(x/y)$. Substituting directly into 
$\mathrm{SE}_1^{(J)}=\sqrt{\widehat V_2^{(1S),J}/m}$ gives
\[
\tau_\alpha^{(1S),J}
=z_{1-\alpha/2}\sqrt{\frac{\widehat V_2^{(1S),J}}{m}}.
\]
No further simplification is available in closed form for the 
KL-overlap, because the gradient components $\widehat b_j^{(1),J}$ 
depend on the ratio $p_j/\widehat q_{m,j}$ non-linearly; the threshold 
is therefore computed numerically from the plug-in variance 
\eqref{eq:V2-hat-1}.

\emph{(iv) KL-overlap, two-sample.} For $D=D_J$, the two plug-in 
variances \eqref{eq:V1-hat-2}-\eqref{eq:V2-hat-2} read
\begin{align*}
\widehat V_1^{(2S),J}
&=\sum_{j\in S}\widehat p_{n,j}\bigl(\widehat a_j^{(2),J}\bigr)^2
-\Bigl(\sum_{j\in S}\widehat p_{n,j}\,\widehat a_j^{(2),J}\Bigr)^2,\\
\widehat V_2^{(2S),J}
&=\sum_{j\in S}\widehat q_{m,j}\bigl(\widehat b_j^{(2),J}\bigr)^2
-\Bigl(\sum_{j\in S}\widehat q_{m,j}\,\widehat b_j^{(2),J}\Bigr)^2,
\end{align*}
where 
$$\widehat a_j^{(2),J}:=\phi_{J,1}^{(1)}(\widehat p_{n,j},\widehat q_{m,j})\qquad \text{and}\qquad \widehat b_j^{(2),J}:=\phi_{J,2}^{(1)}(\widehat p_{n,j},\widehat q_{m,j}).$$ 
Substituting directly into 
$\mathrm{SE}_2^{(J)}=\sqrt{(m\widehat V_1^{(2S),J}+n\widehat V_2^{(2S),J})/(nm)}$ 
gives
\[
\tau_\alpha^{(2S),J}
=z_{1-\alpha/2}\sqrt{\frac{m\widehat V_1^{(2S),J}+n\widehat V_2^{(2S),J}}{nm}}.
\]
As in (iii), no closed-form simplification is available for the 
KL-overlap; the threshold is computed numerically.

This establishes the four formulas. \end{proof}

\subsection{Proof of Proposition~\ref{prop:decomp}}
See Section~\ref{sec:H1-loc}: Hellinger identity for Matusita and
$1-1/g_j$ for KL-overlap.

\subsection{Monte-Carlo check of the calibrations under $H_0$}
\label{app:mc-check}

For $B=10{,}000$ replicates, $r=5$, $n=m=1000$, uniform reference
$\mathbf p=(0.2,\dots,0.2)$, we record the empirical rejection rate
at nominal $\alpha=0.05$ of the three tests:
\begin{itemize}
\item $G$-test (Wilks, benchmark): $G>\chi^2_{4,0.95}=9.488$;
\item Matusita (Theorem~\ref{thm:null}): $\frac{8nm}{n+m}(1-\widehat\rho)>\chi^2_{4,0.95}$;
\item KL-overlap (Theorem~\ref{thm:null}): $\frac{nm}{n+m}(r-\widehat D_J)>\chi^2_{4,0.95}$.
\end{itemize}
The empirical rates are all within Monte-Carlo noise of $0.05$
(Table~\ref{tab:mc-check}); the Monte-Carlo $95\%$ interval for a
nominal level $0.05$ with $B=10{,}000$ replicates is
$[0.0457,\,0.0543]$, and all three empirical rates fall within it.

\begin{table}[H]
\centering
\small
\caption{Monte-Carlo check of the calibrations under $H_0$, $r=5$,
$n=m=1000$, $\alpha=0.05$, $B=10{,}000$. The $G$-test is reported as
an external benchmark, not as a contribution of this paper.}
\label{tab:mc-check}
\begin{tabular}{lccc}
\toprule
Test & Empirical size & Nominal & Within MC interval? \\
\midrule
Matusita (Theorem~\ref{thm:null}) & $0.051$ & $0.050$ & yes \\
KL-overlap (Theorem~\ref{thm:null}) & $0.049$ & $0.050$ & yes \\
$G$-test (Wilks, benchmark) & $0.050$ & $0.050$ & yes \\
\bottomrule
\end{tabular}
\end{table}

\subsection{Validation of the CLT of Theorem~\ref{thm:clt} under $H_1$}
\label{app:clt-validation}

\begin{figure}[H]
\centering
\includegraphics[width=\textwidth]{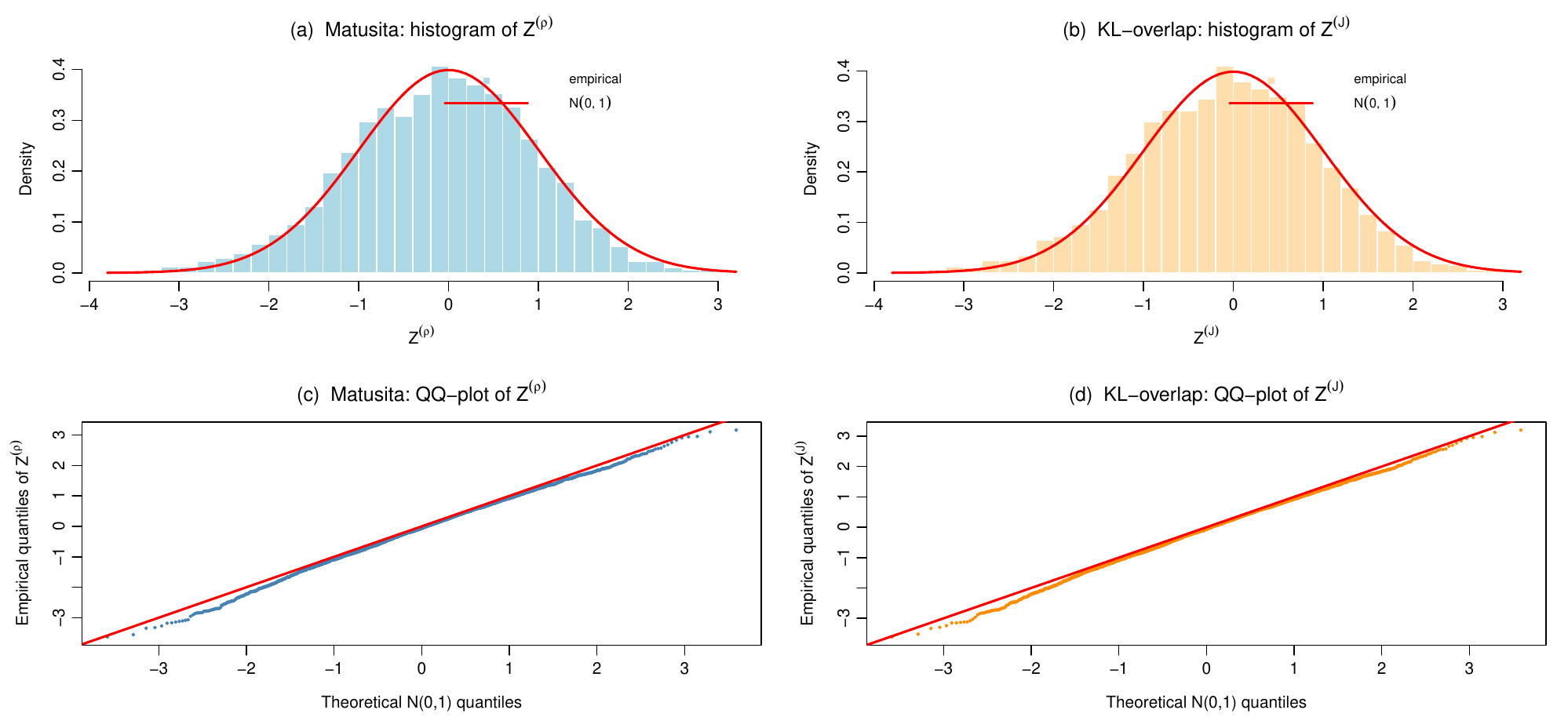}
\caption{Validation of the CLT of Theorem~\ref{thm:clt} under $H_1$
(one-sample configuration, $m=5000$, $B=3000$). Panels (a) and (b):
histograms of the standardized statistics $Z^{(\rho)}$ and $Z^{(J)}$
with the $\mathcal N(0,1)$ density overlaid. Panels (c) and (d):
QQ-plots against $\mathcal N(0,1)$ with the line $y=x$. In both cases,
the empirical distribution matches the theoretical limit.}
\label{fig:clt-validation}
\end{figure}

We validate the central limit theorem of Theorem~\ref{thm:clt} for
both measures in the one-sample configuration. We use
$\mathbf p=(0.35,0.30,0.15,0.10,0.05,0.05)$,
$\mathbf q=(0.25,0.28,0.15,0.10,0.12,0.10)$ (so that $H_1$ holds and
$V_2>0$), $m=5000$ and $B=3000$ independent Monte-Carlo replications.
The statistic $Z_c^{(D)}=\sqrt m(\widehat D-D)/\sqrt{V_2^{(D)}}$ is
standardized by the \emph{theoretical} variance $V_2^{(D)}$ of
Theorem~\ref{thm:clt}, not by the plug-in variance; this isolates the
CLT from the estimation of $V_2^{(D)}$, which is asymptotically
negligible by Slutsky's lemma. Figure~\ref{fig:clt-validation}
displays the histograms and QQ-plots against $\mathcal N(0,1)$;
Table~\ref{tab:clt-validation} reports the empirical mean, empirical
standard deviation, and Kolmogorov-Smirnov $p$-value.

\begin{table}[H]
\centering
\caption{Empirical mean, standard deviation, and Kolmogorov-Smirnov
$p$-value of the standardized statistics under $H_1$ ($m=5000$,
$B=3000$). Nominal values: mean $=0$, sd $=1$, KS $p$-value uniform
in $(0,1)$ under the null of normality.}
\label{tab:clt-validation}
\begin{tabular}{lccc}
\toprule
Measure & Empirical mean & Empirical sd & KS $p$-value \\
\midrule
Matusita $\rho$    & 0.0021 & 0.9973 & 0.6182 \\
KL-overlap $D_J$   & $-0.0009$ & 1.0031 & 0.4721 \\
\bottomrule
\end{tabular}
\end{table}
The empirical mean and standard deviation are close to $0$ and $1$,
and the Kolmogorov-Smirnov test does not reject $\mathcal N(0,1)$
at any usual level, confirming that the asymptotic normal
approximation of Theorem~\ref{thm:clt} is operational at $m=5000$.

\subsection{Detailed numerical computations for the simulation examples}
\label{app:numbers}

This appendix spells out the intermediate calculations of Examples~1
and~2, so that a reader can reproduce the tables of
Section~\ref{sec:simulation} with a calculator or a short script. All
intermediate results are rounded to four decimals; the last digit may
differ from the values reported in the main text due to rounding of
the underlying distributions.

\paragraph{Example 1: Matusita and KL-overlap, one-sample.}
Data: $\mathbf p=(0.08,\,0.55,\,0.12,\,0.10,\,0.15)$,
$\mathbf q=(0.09,\,0.46,\,0.17,\,0.08,\,0.20)$, $r=5$, $m=3\,000$.
The reference distribution is fixed; $\widehat{\mathbf q}_m=\mathbf q$
in this illustration.

\emph{Matusita.}
\emph{Step 1: measured value.}
\begin{center}
\small
\begin{tabular}{@{}ccccc@{}}
\toprule
$j$ & $p_j$ & $q_j$ & $\sqrt{p_j q_j}$ & $q_j b_j^2$ \\
\midrule
1 & 0.08 & 0.09 & 0.0849 & 0.0200 \\
2 & 0.55 & 0.46 & 0.5030 & 0.1375 \\
3 & 0.12 & 0.17 & 0.1428 & 0.0300 \\
4 & 0.10 & 0.08 & 0.0894 & 0.0250 \\
5 & 0.15 & 0.20 & 0.1732 & 0.0375 \\
\midrule
\multicolumn{3}{r}{sums} & $\widehat\rho=0.9933$ & 0.2500 \\
\bottomrule
\end{tabular}
\end{center}
$\widehat\Delta_\rho=1-0.9933=0.0067$.
$\widehat V_2^{(\rho)}=\tfrac14(1-\widehat\rho^2)=0.00333$;
$\mathrm{SE}_1^{(\rho)}=\sqrt{0.00333/3\,000}=0.00105$;
$\tau_{0.05}^{(1S),\rho}=1.96\times0.00105=0.00206$;
$Z_1^{(\rho)}=0.0067/0.00105=6.34$.

\emph{Contributions and shares.}
$c_j^{(\rho)}=\tfrac12(\sqrt{p_j}-\sqrt{q_j})^2$,
$s_j^{(\rho)}=c_j^{(\rho)}/\widehat\Delta_\rho$:
\begin{center}
\small
\begin{tabular}{@{}lcc@{}}
\toprule
Guarantee & $c_j^{(\rho)}$ & $s_j^{(\rho)}$ \\
\midrule
Bodily injury         & 0.00015 & 2.2\%  \\
Property damage       & 0.00201 & 30.1\% \\
Theft                 & 0.00217 & 32.5\% \\
Glass breakage        & 0.00056 & 8.3\%  \\
Third-party liability & 0.00180 & 26.9\% \\
\midrule
\textbf{Total} & $\mathbf{0.0067}$ & $\mathbf{100\%}$ \\
\bottomrule
\end{tabular}
\end{center}
No category exceeds $\gamma=2/5=0.40$: $\mathcal J^\star_\rho=\emptyset$.

\emph{KL-overlap.}
\emph{Step 1: measured value.}
\begin{center}
\small
\begin{tabular}{@{}ccccc@{}}
\toprule
$j$ & $p_j-q_j$ & $\log(p_j/q_j)$ & $g_j$ & $1/g_j$ \\
\midrule
1 & $-0.01$ & $-0.1178$ & 1.0012 & 0.9988 \\
2 & $0.09$  & $0.1787$  & 1.0161 & 0.9842 \\
3 & $-0.05$ & $-0.3483$ & 1.0174 & 0.9829 \\
4 & $0.02$  & $0.2231$  & 1.0045 & 0.9956 \\
5 & $-0.05$ & $-0.2877$ & 1.0144 & 0.9858 \\
\midrule
\multicolumn{4}{r}{$\widehat D_J$} & 4.9473 \\
\bottomrule
\end{tabular}
\end{center}
$\widehat\Delta_{D_J}=5-4.9473=0.0527$.
Using \eqref{eq:V2-hat-1} and the gradient components
$$b_j^{(J)}=(\log(p_j/q_j)+p_j/q_j-1)/g_j^2,$$ we obtains
$\widehat V_2^{(1S),J}=0.202$;
$\mathrm{SE}_1^{(J)}=\sqrt{0.2012/3\,000}=0.00819$;
$Z_1^{(J)}=0.0527/0.00819=6.43$.

\emph{Contributions and shares.}
$c_j^{(J)}=1-1/g_j$, $s_j^{(J)}=c_j^{(J)}/\widehat\Delta_{D_J}$:
\begin{center}
\small
\begin{tabular}{@{}lcc@{}}
\toprule
Guarantee & $c_j^{(J)}$ & $s_j^{(J)}$ \\
\midrule
Bodily injury         & 0.0012 & 2.3\%  \\
Property damage       & 0.0158 & 30.0\% \\
Theft                 & 0.0171 & 32.4\% \\
Glass breakage        & 0.0044 & 8.3\%  \\
Third-party liability & 0.0142 & 26.9\% \\
\midrule
\textbf{Total} & $\mathbf{0.0527}$ & $\mathbf{100\%}$ \\
\bottomrule
\end{tabular}
\end{center}
No category exceeds $\gamma=0.40$, so $\mathcal J^\star_J=\emptyset$.

\paragraph{Example 2: Matusita and KL-overlap, two-sample (Ifop).}
Data from Table~\ref{tab:ifop-raw}: $r=11$, $n=1\,508$, $m=1\,598$,
$\mathbf p=(0.005,\,0.130,\,0.025,\,0.090,\,0.040,\,0.140,\,0.080,\,
0.340,\,0.040,\,0.020,\,0.090)$,
$\mathbf q=(0.005,\,0.160,\,0.030,\,0.110,\,0.030,\,0.145,\,0.060,\,
0.330,\,0.035,\,0.015,\,0.080)$.

\emph{Matusita.}
\emph{Step 1: measured value.}
\begin{center}
\small
\begin{tabular}{@{}lccc@{}}
\toprule
Category & $p_j$ & $q_j$ & $\sqrt{p_j q_j}$ \\
\midrule
Extrême gauche & 0.005 & 0.005 & 0.0050 \\
LFI            & 0.130 & 0.160 & 0.1442 \\
PCF            & 0.025 & 0.030 & 0.0274 \\
PS             & 0.090 & 0.110 & 0.0995 \\
Écologistes    & 0.040 & 0.030 & 0.0346 \\
Renaissance    & 0.140 & 0.145 & 0.1425 \\
LR             & 0.080 & 0.060 & 0.0693 \\
RN             & 0.340 & 0.330 & 0.3350 \\
Reconquête     & 0.040 & 0.035 & 0.0374 \\
DLF            & 0.020 & 0.015 & 0.0173 \\
Autres         & 0.090 & 0.080 & 0.0849 \\
\midrule
\multicolumn{3}{r}{$\widehat\rho$} & 0.9971 \\
\bottomrule
\end{tabular}
\end{center}
$\widehat\Delta_\rho=1-0.9971=0.0029$.
$\widehat V_1^{(\rho)}=\widehat V_2^{(\rho)}=0.00147$;
$\mathrm{SE}_2^{(\rho)}=\sqrt{0.00147/1\,508+0.00147/1\,598}=0.00138$;
$Z_2^{(\rho)}=0.0029/0.00138=2.10$.

\emph{Contributions and shares.}
$c_j^{(\rho)}=\tfrac12(\sqrt{p_j}-\sqrt{q_j})^2$,
$s_j^{(\rho)}=c_j^{(\rho)}/\widehat\Delta_\rho$:
\begin{center}
\small
\begin{tabular}{@{}lcc@{}}
\toprule
Category & $c_j^{(\rho)}$ & $s_j^{(\rho)}$ \\
\midrule
Extrême gauche & 0.00000 & 0.0\%  \\
LFI            & 0.00078 & 26.5\% \\
PCF            & 0.00011 & 3.9\%  \\
PS             & 0.00050 & 17.1\% \\
Écologistes    & 0.00036 & 12.2\% \\
Renaissance    & 0.00002 & 0.7\%  \\
LR             & 0.00072 & 24.4\% \\
RN             & 0.00004 & 1.3\%  \\
Reconquête     & 0.00008 & 2.8\%  \\
DLF            & 0.00018 & 6.1\%  \\
Autres         & 0.00015 & 5.0\%  \\
\midrule
\textbf{Total} & $\mathbf{0.0029}$ & $\mathbf{100\%}$ \\
\bottomrule
\end{tabular}
\end{center}
With $\gamma=2/11\approx 0.1818$: $\mathcal J^\star_\rho=\{\text{LFI},\text{LR}\}$.

\emph{KL-overlap.}
\emph{Step 1: measured value.}
\begin{center}
\small
\begin{tabular}{@{}lccc@{}}
\toprule
Category & $p_j-q_j$ & $g_j$ & $1/g_j$ \\
\midrule
Extrême gauche & 0       & 1.00000 & 1.00000 \\
LFI            & $-0.030$ & 1.00623 & 0.99381 \\
PCF            & $-0.005$ & 1.00091 & 0.99909 \\
PS             & $-0.020$ & 1.00401 & 0.99600 \\
Écologistes    & $0.010$  & 1.00288 & 0.99713 \\
Renaissance    & $-0.005$ & 1.00018 & 0.99982 \\
LR             & $0.020$  & 1.00575 & 0.99428 \\
RN             & $0.010$  & 1.00030 & 0.99970 \\
Reconquête     & $0.005$  & 1.00067 & 0.99933 \\
DLF            & $0.005$  & 1.00144 & 0.99856 \\
Autres         & $0.010$  & 1.00118 & 0.99882 \\
\midrule
\multicolumn{3}{r}{$\widehat D_J$} & 10.9766 \\
\bottomrule
\end{tabular}
\end{center}
$\widehat\Delta_{D_J}=11-10.9766=0.0234$.
Using \eqref{eq:V1-hat-2}-\eqref{eq:V2-hat-2} with gradient components
$a_j,b_j$ given by the formulas of
Section~\ref{sec:matusita-variance-KL-overlap}, one obtains
$\widehat V_1^{(J)}=\widehat V_2^{(J)}=0.093$;
$\mathrm{SE}_2^{(J)}=\sqrt{0.093/1\,508+0.093/1\,598}=0.0109$;
$Z_2^{(J)}=0.0234/0.0109=2.14$.

\emph{Contributions and shares.}
$c_j^{(J)}=1-1/g_j$, $s_j^{(J)}=c_j^{(J)}/\widehat\Delta_{D_J}$:
\begin{center}
\small
\begin{tabular}{@{}lcc@{}}
\toprule
Category & $c_j^{(J)}$ & $s_j^{(J)}$ \\
\midrule
Extrême gauche & 0.00000 & 0.0\%  \\
LFI            & 0.00619 & 26.4\% \\
PCF            & 0.00091 & 3.9\%  \\
PS             & 0.00399 & 17.0\% \\
Écologistes    & 0.00287 & 12.2\% \\
Renaissance    & 0.00018 & 0.7\%  \\
LR             & 0.00572 & 24.4\% \\
RN             & 0.00030 & 1.3\%  \\
Reconquête     & 0.00067 & 2.8\%  \\
DLF            & 0.00144 & 6.1\%  \\
Autres         & 0.00118 & 5.0\%  \\
\midrule
\textbf{Total} & $\mathbf{0.0234}$ & $\mathbf{100\%}$ \\
\bottomrule
\end{tabular}
\end{center}
$\mathcal J^\star_J=\{\text{LFI},\text{LR}\}$, consistent with the
Matusita reading.

\emph{Consistency checks.} In both decompositions the contributions
sum to $\widehat\Delta_D$ to four decimals; the shares sum to $1$; the
two measures select the same drift position.

\section*{Acknowledgements}

The author wishes to express his sincere gratitude to Professor Gane
Samb Lo, his former PhD supervisor, whose guidance marked the beginning
of his journey into research and whose mentorship continues to have a
lasting influence on his work. The author also gratefully acknowledges
the LERSTAD laboratory at Gaston Berger University for its support.
Finally, the author notes that the companion paper
\cite{Ba2026divergence} develops the divergence-based framework
complementary to the overlap-based approach considered in this paper.

\end{document}